\documentclass[12pt]{article}
\usepackage{amssymb,amsmath,amsfonts,amsthm,eurosym,geometry,ulem,graphicx,caption,color,setspace,sectsty,comment,footmisc,caption,pdflscape,subfigure,array,booktabs,longtable,diagbox,datetime,tikz,wrapfig,float,enumitem}
\usepackage{multirow}
\usepackage{colortbl}
\usepackage{array}
\usepackage{rotating}
\usepackage{xcolor}
\usepackage{adjustbox}
\usepackage[authoryear]{natbib}
\usepackage[colorlinks=true,linkcolor=blue!50!black,citecolor=blue!50!black,urlcolor=blue!50!black]{hyperref}
\newtheorem{definition}{Definition}
\newtheorem{proposition}{Proposition}
\newtheorem{observation}{Observation}

\newtheorem{lemma}{Lemma}

\sectionfont{\fontsize{14}{13}\selectfont\centering}
\subsectionfont{\fontsize{12}{13}\selectfont\centering}
\subsubsectionfont{\fontsize{12}{12}\mdseries}

\title{Contextually Private Mechanisms: Comment}

\author{
Soo Hong Chew\thanks{Southwestern University of Finance and Economics and National University of Singapore}
\and
Wenqian Wang\thanks{Southwestern University of Finance and Economics}
\and
Zhiwen Zheng\thanks{Southwestern University of Finance and Economics}
\thanks{Corresponding author: zheng.zhiwen.cn@gmail.com}
}
\date{September, 2026}

\begin{document}

\begin{titlepage}
\maketitle
\onehalfspacing

\begin{abstract}
 
    \citet{HH2026} study privacy in dynamic protocols implementing any given social choice rule. A \textit{contextual privacy violation} occurs when a protocol elicits information about an individual that is unnecessary for implementation. For the $k$-item Vickrey auction rule, they propose an \textit{ascending-join protocol} and claim it is \textit{maximally contextually private}: no other protocol implementing this rule produces a proper subset of its contextual privacy violations. We disprove this claim by counterexample. We construct an \textit{exhaustive-challenge protocol} that is maximally contextually private and produces a subset---and, under mild conditions, a proper subset---of the ascending-join protocol's contextual privacy violations.

\vspace{0.15in}

\end{abstract}
\setcounter{page}{0}
\thispagestyle{empty}
\end{titlepage}

\pagebreak \newpage
\onehalfspacing

\newpage

\section{Introduction}

\citet{HH2026} propose a comparison for privacy preservation in dynamic protocols that implement any given social choice rule. A protocol produces a \textit{contextual privacy violation} for an agent whenever it distinguishes between two type profiles that differ only in that agent's type and yield the same outcome, thereby eliciting information superfluous for implementation. Protocols are ordered by inclusion of their sets of contextual privacy violations. A protocol is \textit{maximally contextually private} if no other protocol implementing the same rule produces a proper subset of its contextual privacy violations.

For the $k$-item Vickrey auction rule, \citet{HH2026} propose an \textit{ascending-join protocol} $P^{AJ}$ and claim in their Theorem~2 that it is maximally contextually private. The protocol repeatedly queries the lowest-indexed bidder who can rule out the unique minimal outcome consistent with the information revealed. Their stated order on outcomes may however have multiple minima when $k\geq2$, so we use the total order implicit in their analysis, which agrees with their stated order when $k=1$. More substantively, by verifying the winner set and price jointly, $P^{AJ}$ may elicit information relevant only to the final price before the winner set is determined. Subsequent reports may render this information irrelevant to the final outcome, producing avoidable contextual privacy violations.

In this paper, we first present a counterexample to the claim that $P^{AJ}$ is maximally contextually private. We then construct an \textit{exhaustive-challenge protocol} $P^{EC}$ that adopts a winners-first approach. Its first stage elicits only information that affects which bidders win; once the winner set is fixed, its second stage elicits any additional information needed to determine the price. We prove that $P^{EC}$ produces a subset of the contextual privacy violations of $P^{AJ}$, with strict inclusion if each bidder has at least three possible types and there are at least three more bidders than items. We further prove that $P^{EC}$ is itself maximally contextually private. Neither the general framework of \citet{HH2026} nor the existence of a maximally contextually private protocol for the $k$-item Vickrey auction rule is at issue; what fails is the identification of $P^{AJ}$ as such a protocol.

This paper is organized as follows. Section \ref{sec:defi} introduces definitions. Section \ref{sec:exam} provides a counterexample. Section \ref{sec:ec} presents our exhaustive-challenge protocol. Proofs are in the Appendix.

\section{Definitions}
\label{sec:defi}

Relative to the more general framework of \citet{HH2026}, we focus on the finite $k$-item Vickrey auction environment and simplify some notation by discarding nature's selection of type profiles and the information sets in the dynamic protocols, which can be dropped without harm for our purpose.


There are $n\geq 2$ bidders in $N=\{1,\ldots,n\}$ and $1\leq k\leq n-1$ identical items. Each bidder $i\in N$ has a private value, or type, $\theta_i$ for one item, drawn from the common finite set $\Theta_i=\Theta\subset\mathbb R_+$, where $|\Theta|\geq 2$. The space of type profiles is $\boldsymbol{\Theta}=\prod_{i=1}^n\Theta_i=\Theta^n$.

The possible outcomes of an auction are given by $X=\{(W,t):W\subseteq N,|W|=k,t\in\Theta\}$, where $W$ is the set of winners and $t$ is the common price paid by each winner. The $k$-item Vickrey auction rule is a function $\phi(\boldsymbol{\theta})=(W^{\phi}(\boldsymbol{\theta}),t^{\phi}(\boldsymbol{\theta}))$ from $\boldsymbol{\Theta}$ to $X$ such that $t^{\phi}(\boldsymbol{\theta})$ is the $(k+1)$st-highest component of $\boldsymbol{\theta}$, and $W^{\phi}(\boldsymbol{\theta})$ is the set of the $k$ highest-value bidders, with ties broken in favor of lower-indexed bidders.

By Proposition~1 and Lemma~1 of \citet{HH2026}, for the analysis of their privacy notion, it is without loss of generality to consider \emph{partitional protocols}. A partitional protocol computing $\phi$ can be represented by an iterative partition $P$, a directed rooted tree that successively partitions the space of type profiles. The initial node of $P$ is $\boldsymbol{\Theta}$ and each node is a product subset $\tilde{\boldsymbol{\Theta}} = \prod_{i=1}^n\tilde{\Theta}_i\subseteq\boldsymbol{\Theta}$. If a node $\tilde{\boldsymbol{\Theta}}$ is non-terminal, there is a unique bidder $i$, called the \emph{active bidder} at $\tilde{\boldsymbol{\Theta}}$, such that its children are $\{a_i\times\tilde{\boldsymbol{\Theta}}_{-i}: a_i\in A_i(\tilde{\boldsymbol{\Theta}})\}$, where $A_i(\tilde{\boldsymbol{\Theta}})$ is a non-trivial partition of $\tilde{\Theta}_i$ and $\tilde{\boldsymbol{\Theta}}_{-i}=\prod_{j\neq i}\tilde{\Theta}_j$. If $\tilde{\boldsymbol{\Theta}}$ is terminal, there exists $x\in X$ such that $\phi(\boldsymbol{\theta})=x$ for every $\boldsymbol{\theta}\in\tilde{\boldsymbol{\Theta}}$. The terminal nodes of $P$ induce a partition $\Pi(P)$ of $\boldsymbol{\Theta}$, referred to as its \emph{final partition}. We say that $P$ \emph{distinguishes} $\boldsymbol{\theta},\boldsymbol{\theta}'\in\boldsymbol{\Theta}$ if they lie in different cells of $\Pi(P)$. For a bidder $i$ with type $\theta_i$, the truth-telling strategy prescribes that, whenever she is called to act at a node $\tilde{\boldsymbol{\Theta}}$, she chooses the unique action $a_i\in A_i(\tilde{\boldsymbol{\Theta}})$ such that $\theta_i\in a_i$. The privacy analysis assumes that every bidder follows the truth-telling strategy.

\begin{definition}
A partitional protocol $P$ computing $\phi$ produces a \textbf{contextual privacy violation} for bidder $i$ at $\boldsymbol{\theta}=(\theta_i,\boldsymbol{\theta}_{-i})\in\boldsymbol{\Theta}$ if there exists $\theta_i'\in\Theta_i$ with $\theta_i'\neq\theta_i$ such that $P$ distinguishes $\boldsymbol{\theta}$ and $(\theta_i',\boldsymbol{\theta}_{-i})$, but $\phi(\boldsymbol{\theta})=\phi(\theta_i',\boldsymbol{\theta}_{-i})$.
\end{definition}

Let $\Gamma(P)\subseteq\boldsymbol{\Theta}\times N$ be the set of pairs $(\boldsymbol{\theta},i)$ for which $P$ produces a contextual privacy violation for bidder $i$ at $\boldsymbol{\theta}$.

\begin{definition}
Let $P$ and $P'$ be partitional protocols computing $\phi$. $P$ is \textbf{more contextually private} than $P'$ if $\Gamma(P)\subseteq\Gamma(P')$, and is strictly more contextually private than $P'$ if $\Gamma(P)\subsetneq\Gamma(P')$. 
\end{definition}

To define the ascending-join protocol $P^{AJ}$ in \citet{HH2026}, we will use the following lexicographic order on auction outcomes. Let $(W, t)$ and $(W', t')$ be two possible auction outcomes. After listing the elements of $W$ and $W'$ in increasing order, write $W<W'$ if the element from $W$ is smaller at the first position at which the two lists differ; and write $(W, t) < (W', t')$ if $t < t'$ or if $t = t'$ and $W < W'$. Haupt and Hitzig also order outcomes lexicographically, first by price and then by the winner set, using the strong set order to compare winner sets. Their order coincides with ours when $k=1$. When $k\geq2$, however, the incompleteness of the strong set order may leave multiple possible outcomes minimal at a node, for which their protocol is not well-defined.\footnote{For example, let $k=2$ and $n\geq3$. At the initial node, the outcomes $(\{1,2\},\min\Theta)$ and $(\{1,3\},\min\Theta)$ are both possible and minimal under their stated order.} Notice that this distinction is inessential to our counterexample which considers $k=1$. For any non-empty subset $\tilde{\boldsymbol{\Theta}} \subseteq \boldsymbol{\Theta}$, let $\phi(\tilde{\boldsymbol{\Theta}})=\{\phi(\boldsymbol{\theta}):\boldsymbol{\theta}\in\tilde{\boldsymbol{\Theta}}\}$.

\begin{definition}
 The \textbf{ascending-join protocol} $P^{AJ}$ is defined inductively as follows. Starting from the initial node $\boldsymbol{\Theta}$, for each node $\tilde{\boldsymbol{\Theta}}$ in $P^{AJ}$, let $x=\min \phi(\tilde{\boldsymbol{\Theta}})$, defined by the above order, be the unique tentative outcome.

At a non-terminal node $\tilde{\boldsymbol{\Theta}}$, query the lowest-indexed bidder who can rule out the tentative outcome $x$ using her information alone, i.e., for whom both cells of the following binary partition are non-empty.

$$\{\theta_i\in\tilde{\Theta}_i: \forall \boldsymbol{\theta}_{-i}\in\tilde{\boldsymbol{\Theta}}_{-i}, \phi(\theta_i,\boldsymbol{\theta}_{-i})\neq x\} \mbox{ (rule out $x$) }, $$ 
$$\{\theta_i\in\tilde{\Theta}_i: \exists \boldsymbol{\theta}_{-i}\in\tilde{\boldsymbol{\Theta}}_{-i}, \phi(\theta_i,\boldsymbol{\theta}_{-i})=x\} \mbox{ (do not rule out $x$) }.$$ 

The active bidder chooses between the two subsets at $\tilde{\boldsymbol{\Theta}}$. The protocol terminates and the tentative outcome $x$ becomes final if no bidder can rule out $x$.
\end{definition}

\citet{HH2026} claim that $P^{AJ}$ is maximally contextually private in their Theorem 2, i.e., there is no other partitional protocol $P$ computing $\phi$ such that $\Gamma(P) \subsetneq \Gamma(P^{AJ})$. In the next section, we construct a counterexample showing that this claim does not hold in general.

\section{Counterexample}
\label{sec:exam}
\begin{figure}[H]
    \centering
    \begin{tikzpicture}[
        player/.style={font=\small, align=center, inner sep=1pt, outer sep=2pt},
        terminal/.style={font=\small, inner sep=1pt, outer sep=2pt},
        omit/.style={font=\Large, inner sep=0pt, outer sep=2pt},
        lab/.style={font=\scriptsize, inner sep=1pt},
        every node/.style={font=\small}, scale=0.9
    ]
    
    \def\AJnode#1#2{\shortstack[c]{$#1$\\[-2pt]{\scriptsize $x=#2$}}}
    
    \node[player] (N2a) at (0,0) {\AJnode{2}{(\{1\},1)}};
    \node[omit] (O1) at (-1.8,0) {$\vdots$};
    
    \node[player] (N1) at (0,-1.6) {\AJnode{1}{(\{2\},1)}};
    \node[omit] (O2) at (-1.8,-1.6) {$\vdots$};
    
    \node[player] (N3a) at (0,-3.2) {\AJnode{3}{(\{2\},1)}};
    
    \node[player] (N4a) at (-3,-5.0) {\AJnode{4}{(\{2\},1)}};
    \node[terminal] (T21) at (-4.6,-6.8) {$(\{2\},1)$};
    
    \node[player] (N4b) at (-1.4,-6.8) {\AJnode{4}{(\{2\},2)}};
    \node[terminal] (T22a) at (-3,-8.4) {$(\{2\},2)$};
    
    \node[player] (N2b) at (0.2,-8.4) {\AJnode{2}{(\{4\},2)}};
    \node[terminal] (T42a) at (-1.4,-10.0) {$(\{4\},2)$};
    \node[terminal] (T23a) at (1.8,-10.0) {$(\{2\},3)$};
    
    \node[player] (N3b) at (3.0,-5.0) {\AJnode{3}{(\{2\},2)}};
    \node[omit] (O3) at (1.4,-6.8) {$\vdots$};
    
    \node[player] (N4c) at (4.6,-6.8) {\AJnode{4}{(\{2\},2)}};
    \node[terminal] (T22b) at (3.0,-8.4) {$(\{2\},2)$};
    
    \node[player] (N2c) at (6.2,-8.4) {\AJnode{2}{(\{4\},2)}};
    \node[terminal] (T42b) at (4.6,-10.0) {$(\{4\},2)$};
    \node[terminal] (T23b) at (7.8,-10.0) {$(\{2\},3)$};
    
    \draw (N2a.west) -- node[lab, above] {$\{1\}$} (O1.east);
    \draw (N2a.south) -- node[lab, right] {$\{2,3\}$} (N1.north);
    
    \draw (N1.west) -- node[lab, above] {$\{2,3\}$} (O2.east);
    \draw (N1.south) -- node[lab, right] {$\{1\}$} (N3a.north);
    
    \draw (N3a) -- node[lab, pos=.47, above left, xshift=-2pt, yshift=2pt] {$\{1\}$} (N4a);
    \draw (N3a) -- node[lab, pos=.47, above right, xshift=2pt, yshift=2pt] {$\{2,3\}$} (N3b);
    
    \draw (N4a) -- node[lab, pos=.47, above left, xshift=-2pt, yshift=2pt] {$\{1\}$} (T21);
    \draw (N4a) -- node[lab, pos=.47, above right, xshift=2pt, yshift=2pt] {$\{2,3\}$} (N4b);
    
    \draw (N4b) -- node[lab, pos=.47, above left, xshift=-2pt, yshift=2pt] {$\{2\}$} (T22a);
    \draw (N4b) -- node[lab, pos=.47, above right, xshift=2pt, yshift=2pt] {$\{3\}$} (N2b);
    
    \draw (N2b) -- node[lab, pos=.47, above left, xshift=-2pt, yshift=2pt] {$\{2\}$} (T42a);
    \draw (N2b) -- node[lab, pos=.47, above right, xshift=2pt, yshift=2pt] {$\{3\}$} (T23a);
    
    \draw (N3b) -- node[lab, pos=.47, above left, xshift=-2pt,yshift=3pt] {$\{3\}$} (O3);
    \draw (N3b) -- node[lab, pos=.47, above right, xshift=2pt,yshift=2pt] {$\{2\}$} (N4c);
    
    \draw (N4c) -- node[lab, pos=.47, above left, xshift=-2pt, yshift=2pt] {$\{1,2\}$} (T22b);
    \draw (N4c) -- node[lab, pos=.47, above right, xshift=2pt, yshift=2pt] {$\{3\}$} (N2c);
    
    \draw (N2c) -- node[lab, pos=.47, above left, xshift=1pt, yshift=2pt] {$\{2\}$} (T42b);
    \draw (N2c) -- node[lab, pos=.47, above right, xshift=2pt, yshift=2pt] {$\{3\}$} (T23b);
    
    \end{tikzpicture}
    \vspace{6pt}
    \caption{Ascending-join protocol $P^{AJ}$}
    \label{figajp}
\end{figure}
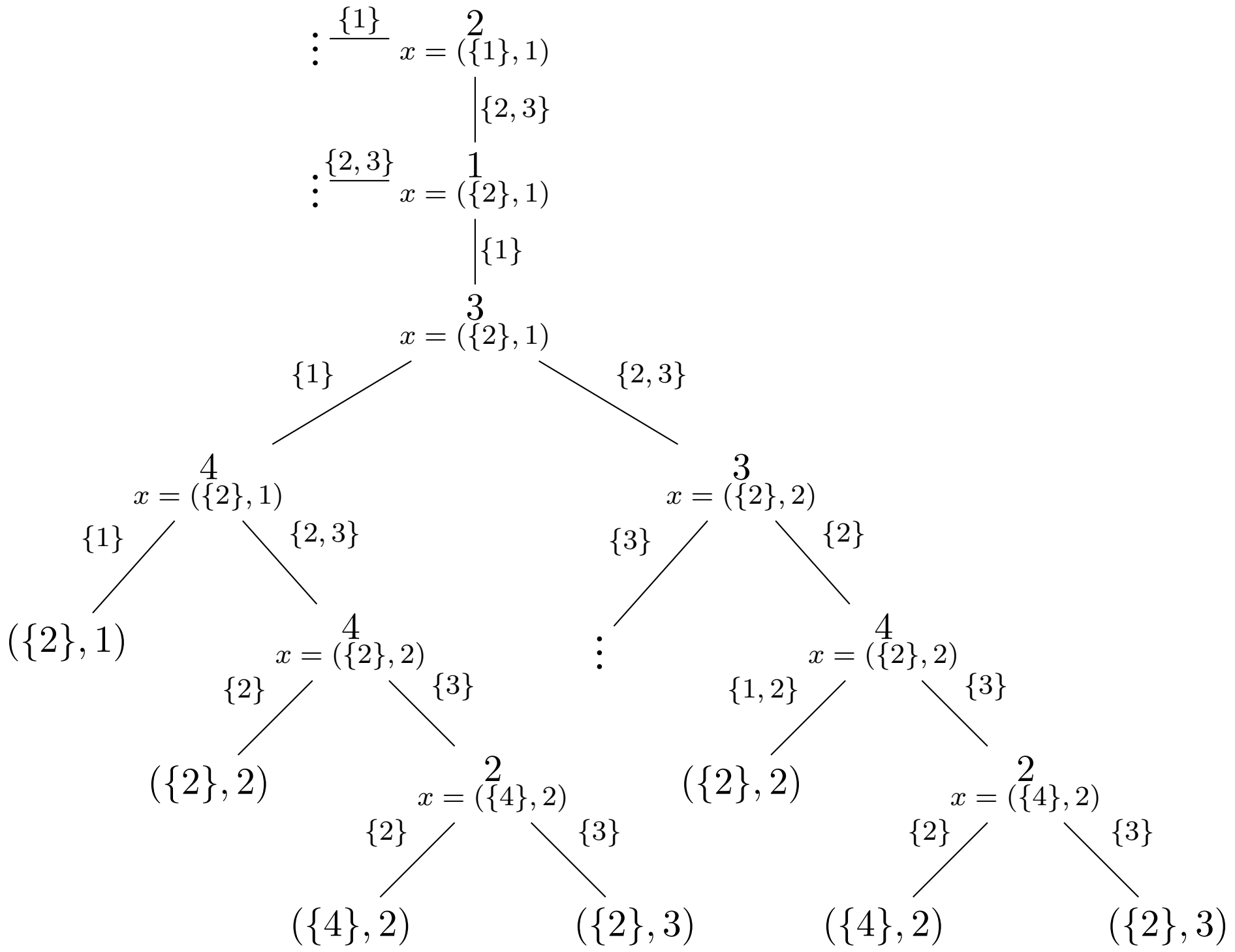

Consider an auction with four bidders, $N=\{1,2,3,4\}$, competing for one item. Each bidder has one of three possible values, $\Theta=\{1,2,3\}$. Figure \ref{figajp} presents the ascending-join protocol $P^{AJ}$ computing the Vickrey auction rule $\phi$. In Figure \ref{figajp}, each non-terminal node is associated with an active bidder $i$ and a tentative outcome $x$, and the two edges from this node represent bidder $i$'s type-revealing actions: one rules out $x$ and the other does not. Terminal nodes are labeled by outcomes and ellipses denote omitted branches. In all three figures, each ellipsis represents a subtree that is omitted for brevity; these subtrees are identical across figures and correspond to the branches where bidder $2$ chooses $\{1\}$, bidder $1$ chooses $\{2,3\}$, and bidder $3$ chooses $\{3\}$, respectively.

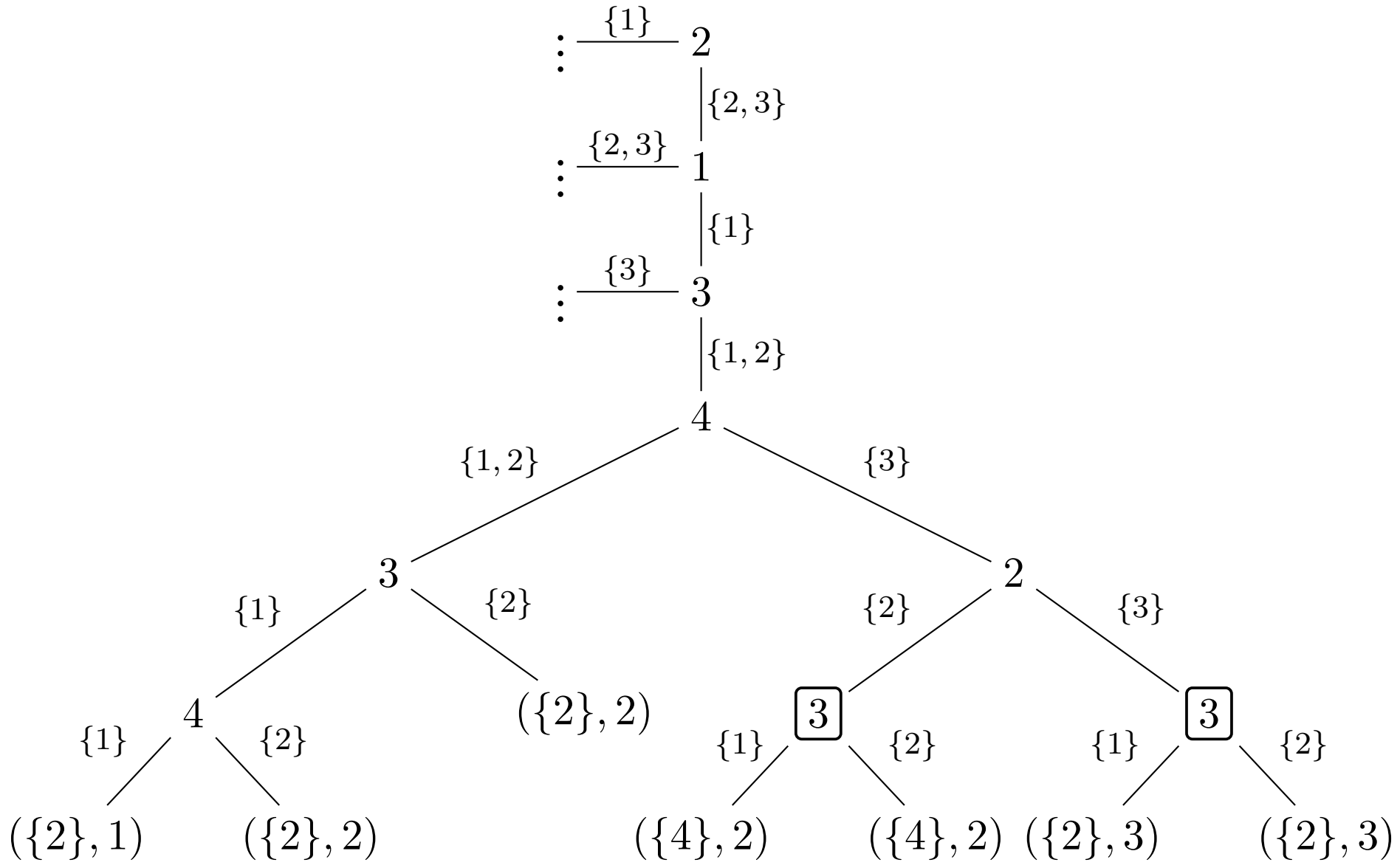
\begin{figure}[H]
    \centering
    \begin{tikzpicture}[
        player/.style={font=\small, inner sep=1pt, outer sep=2pt},
        terminal/.style={font=\small, inner sep=1pt, outer sep=2pt},
        omit/.style={font=\Large, inner sep=0pt, outer sep=2pt},
        lab/.style={font=\scriptsize, inner sep=1pt},
        every node/.style={font=\small}, scale=0.7,redundant/.style={
            player,
            draw=black,
            line width=0.7pt,
            rounded corners=1.5pt,
            inner sep=3pt
        }
    ]
    
    \node[player] (N2a) at (0,0) {$2$};
    \node[omit] (O1) at (-1.8,0) {$\vdots$};
    
    \node[player] (N1) at (0,-1.6) {$1$};
    \node[omit] (O2) at (-1.8,-1.6) {$\vdots$};
    
    \node[player] (N3a) at (0,-3.2) {$3$};
    
    \node[omit] (O3) at (-1.8,-3.2) {$\vdots$};
    
    \node[player] (N4a) at (0,-4.8) {$4$};
    
    \node[player] (N3b) at (-4,-6.8) {$3$};
    
    \node[player] (N4b) at (-6.5,-8.6) {$4$};
    \node[terminal] (T21) at (-8,-10.2) {$(\{2\},1)$};
    \node[terminal] (T22a) at (-5,-10.2) {$(\{2\},2)$};
    
    \node[terminal] (T22b) at (-1.5,-8.6) {$(\{2\},2)$};
    
    \node[player] (N2b) at (4,-6.8) {$2$};
    
    \node[redundant] (N3c) at (1.5,-8.6) {{$3$}};
    \node[terminal] (T42a) at (0,-10.2) {$(\{4\},2)$};
    \node[terminal] (T42b) at (3,-10.2) {$(\{4\},2)$};
    
    \node[redundant] (N3d) at (6.5,-8.6) {{$3$}};
    \node[terminal] (T23a) at (5,-10.2) {$(\{2\},3)$};
    \node[terminal] (T23b) at (8,-10.2) {$(\{2\},3)$};
    
    \draw (N2a.west) -- node[lab, above] {$\{1\}$} (O1.east);
    \draw (N2a.south) -- node[lab, right] {$\{2,3\}$} (N1.north);
    
    \draw (N1.west) -- node[lab, above] {$\{2,3\}$} (O2.east);
    \draw (N1.south) -- node[lab, right] {$\{1\}$} (N3a.north);
    
    \draw (N3a) -- node[lab, right] {$\{1,2\}$} (N4a);
    \draw (N3a) -- node[lab, above] {$\{3\}$} (O3);
    
    \draw (N4a) -- node[lab, pos=.47, above left, xshift=-2pt, yshift=2pt] {$\{1,2\}$} (N3b);
    \draw (N4a) -- node[lab, pos=.47, above right, xshift=2pt, yshift=2pt] {$\{3\}$} (N2b);
    
    \draw (N3b) -- node[lab, pos=.47, above left, xshift=-2pt, yshift=2pt] {$\{1\}$} (N4b);
    \draw (N3b) -- node[lab, pos=.47, above right, xshift=2pt, yshift=2pt] {$\{2\}$} (T22b);
    
    \draw (N4b) -- node[lab, pos=.47, above left, xshift=-2pt, yshift=2pt] {$\{1\}$} (T21);
    \draw (N4b) -- node[lab, pos=.47, above right, xshift=2pt, yshift=2pt] {$\{2\}$} (T22a);
    
    \draw (N2b) -- node[lab, pos=.47, above left, xshift=-2pt, yshift=2pt] {$\{2\}$} (N3c);
    \draw (N2b) -- node[lab, pos=.47, above right, xshift=2pt, yshift=2pt] {$\{3\}$} (N3d);
    
    \draw (N3c) -- node[lab, pos=.47, above left, xshift=2pt, yshift=2pt] {$\{1\}$} (T42a);
    \draw (N3c) -- node[lab, pos=.47, above right, xshift=2pt, yshift=2pt] {$\{2\}$} (T42b);
    
    \draw (N3d) -- node[lab, pos=.47, above left, xshift=-2pt, yshift=2pt] {$\{1\}$} (T23a);
    \draw (N3d) -- node[lab, pos=.47, above right, xshift=2pt, yshift=2pt] {$\{2\}$} (T23b);
    
    \end{tikzpicture}
    \vspace{6pt}
    \caption{A protocol $P$ with the same contextual privacy violations as $P^{AJ}$}
    \label{figeajp}
\end{figure}

\begin{figure}[H]
    \centering
    \begin{tikzpicture}[
        player/.style={font=\small, inner sep=1pt, outer sep=2pt},
        terminal/.style={font=\small, inner sep=1pt, outer sep=2pt},
        omit/.style={font=\Large, inner sep=0pt, outer sep=2pt},
        lab/.style={font=\scriptsize, inner sep=1pt},
        every node/.style={font=\small}, scale=0.7
    ]
    
    \node[player] (N2a) at (0,0) {$2$};
    \node[omit] (O1) at (-1.8,0) {$\vdots$};
    
    \node[player] (N1) at (0,-1.6) {$1$};
    \node[omit] (O2) at (-1.8,-1.6) {$\vdots$};
    
    \node[player] (N3a) at (0,-3.2) {$3$};
    
    \node[omit] (O3) at (-1.8,-3.2) {$\vdots$};
    
    \node[player] (N4a) at (0,-4.8) {$4$};
    
    \node[player] (N3b) at (-4,-6.8) {$3$};
    
    \node[player] (N4b) at (-6.5,-8.6) {$4$};
    \node[terminal] (T21) at (-8,-10.2) {$(\{2\},1)$};
    \node[terminal] (T22a) at (-5,-10.2) {$(\{2\},2)$};
    
    \node[terminal] (T22b) at (-1.5,-8.6) {$(\{2\},2)$};
    
    \node[player] (N2b) at (4,-6.8) {$2$};
    
    \node[terminal] (T42) at (1.5,-8.6) {$(\{4\},2)$};
    
    \node[terminal] (T23) at (6.5,-8.6) {$(\{2\},3)$};

    \draw (N2a.west) -- node[lab, above] {$\{1\}$} (O1.east);
    \draw (N2a.south) -- node[lab, right] {$\{2,3\}$} (N1.north);
    
    \draw (N1.west) -- node[lab, above] {$\{2,3\}$} (O2.east);
    \draw (N1.south) -- node[lab, right] {$\{1\}$} (N3a.north);
    
    \draw (N3a) -- node[lab, right] {$\{1,2\}$} (N4a);
    \draw (N3a) -- node[lab, above] {$\{3\}$} (O3);
    
    \draw (N4a) -- node[lab, pos=.47, above left, xshift=-2pt, yshift=2pt] {$\{1,2\}$} (N3b);
    \draw (N4a) -- node[lab, pos=.47, above right, xshift=2pt, yshift=2pt] {$\{3\}$} (N2b);
    
    \draw (N3b) -- node[lab, pos=.47, above left, xshift=-2pt, yshift=2pt] {$\{1\}$} (N4b);
    \draw (N3b) -- node[lab, pos=.47, above right, xshift=2pt, yshift=2pt] {$\{2\}$} (T22b);
    
    \draw (N4b) -- node[lab, pos=.47, above left, xshift=-2pt, yshift=2pt] {$\{1\}$} (T21);
    \draw (N4b) -- node[lab, pos=.47, above right, xshift=2pt, yshift=2pt] {$\{2\}$} (T22a);
    
    \draw (N2b) -- node[lab, pos=.47, above left, xshift=-2pt, yshift=2pt] {$\{2\}$} (T42);
    \draw (N2b) -- node[lab, pos=.47, above right, xshift=2pt, yshift=2pt] {$\{3\}$} (T23);

    \end{tikzpicture}
    \vspace{6pt}
    \caption{A protocol $P^{EC}$ strictly more contextually private than $P^{AJ}$}
    \label{figec}
\end{figure}
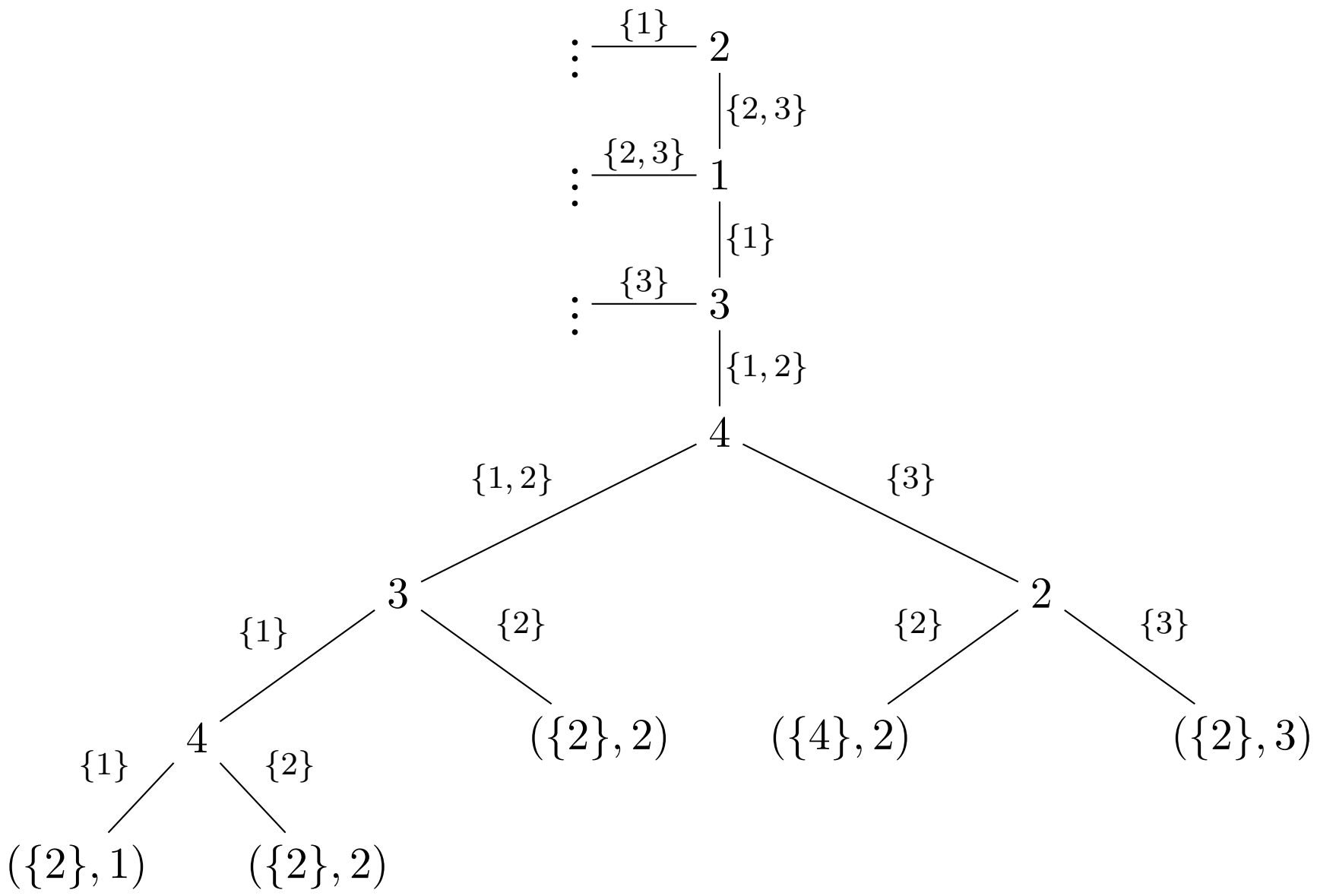

The protocol $P$ in Figure \ref{figeajp}, which reorganizes the queries displayed in Figure \ref{figajp} while leaving the three omitted branches unchanged, also computes $\phi$ and induces the same final partition as $P^{AJ}$.\footnote{In addition to the three omitted subtrees, it is straightforward to see that the same seven terminal nodes appear in both $P^{AJ}$ and $P$.} Therefore, the two protocols produce the same set of contextual privacy violations, i.e., $\Gamma(P^{AJ})=\Gamma(P)$. In protocol $P$, the queries at the two boxed decision nodes of bidder $3$ are redundant because her choices at these nodes do not affect the outcome, producing avoidable contextual privacy violations. The protocol $P^{EC}$ in Figure \ref{figec} removes these two superfluous queries.\footnote{Tentative outcomes are defined only for $P^{AJ}$; accordingly, the corresponding labels are omitted from the nodes in Figures~\ref{figeajp} and~\ref{figec}.} We next show how $P^{EC}$ is strictly more contextually private than $P^{AJ}$.

As $P^{EC}$ is obtained from $P$ by suppressing the two redundant queries, we have $\Gamma(P^{EC})\subseteq\Gamma(P)=\Gamma(P^{AJ})$.\footnote{Since $P^{EC}$ induces a strictly coarser final partition than $P^{AJ}$, it also provides a counterexample to Proposition SC.3 of \citet{HH2026}, which asserts that $P^{AJ}$ is minimally relatively informative in the sense of \citet{mackenzie2022menu}.} Let $\boldsymbol{\theta}=(1,2,1,3)$ and $\boldsymbol{\theta}'=(1,2,2,3)$. Since $\phi(\boldsymbol{\theta})=\phi(\boldsymbol{\theta}')=(\{4\},2)$ and $P^{AJ}$ distinguishes $\boldsymbol{\theta}$ and $\boldsymbol{\theta}'$, the protocol produces contextual privacy violations of bidder $3$ at both $\boldsymbol{\theta}$ and $\boldsymbol{\theta}'$. However, $P^{EC}$ does not distinguish $\boldsymbol{\theta}$ and $\boldsymbol{\theta}'$, and the only other type profile $\boldsymbol{\theta}''=(1,2,3,3) \in \boldsymbol{\Theta}$ with $\boldsymbol{\theta}''_{-3}=\boldsymbol{\theta}_{-3}=\boldsymbol{\theta}'_{-3}$ leads to a different outcome $\phi(\boldsymbol{\theta}'')=(\{3\},3)$. Therefore, we have $\{(\boldsymbol{\theta},3),(\boldsymbol{\theta}',3)\}\subseteq \Gamma(P^{AJ})\setminus \Gamma(P^{EC})$. This analysis shows that $P^{EC}$ produces a set of contextual privacy violations that is a proper subset of those produced by $P^{AJ}$, establishing that $P^{AJ}$ is not maximally contextually private.

\section{Exhaustive-Challenge Protocol}
\label{sec:ec}

The counterexample in the last section points to a type of avoidable contextual privacy violation produced by the ascending-join protocol $P^{AJ}$. Suppose $\lvert \Theta \rvert \geq 3$ and let $t$ and $t^+$ be two arbitrary consecutive types with $t<t^+<\max \Theta$. When $n \geq k+3$, $P^{AJ}$ can reach a type of node with a tentative outcome $(W,t)$ such that (i) every bidder in $W$ has revealed possible types $\{\theta\in\Theta:\theta \geq t^+\}$ and (ii) there are at least two bidders who can rule out $(W,t)$, and each of them has a higher index than every bidder in $W$ and has not previously acted.\footnote{As \citet{HH2026} point out, for any $t\in\Theta$, $P^{AJ}$ can reach a node at which bidders in $I=\{l,\ldots,n\}\subsetneq N$ have never acted; among the bidders in $N\setminus I$, exactly $k+1$ bidders $R=\{j^1,\ldots,j^{k+1}\}$, indexed so that $j^1<\cdots<j^{k+1}$, have possible types $\{\theta\in\Theta:\theta\geq t\}$; and every bidder in $N\setminus(I\cup R)$, if any, has possible types below $t$. The initial node is such a node with $t=\min \Theta$ and $l=k+2$. From such a node, consider the branch on which, for each $r=k+1,k,\ldots,2$, bidder $j^r$ chooses $\{\theta\in\Theta:\theta>t\}$, thereby ruling out the tentative outcome $(R\setminus\{j^r\},t)$, and bidder $j^1$ then chooses $\{t\}$, thereby not ruling out $(\{j^2,\ldots,j^{k+1}\},t)$. If $l<n$ and there is $t^+ \in \Theta$ with $t<t^+<\max\Theta$, the resulting node has the properties stated in the text.} The active bidder $i$ at such a node first chooses between $\{\theta_i\in\Theta:\theta_i\leq t\}$ (do not rule out $(W, t)$) and $\{\theta_i\in\Theta:\theta_i\geq t^+\}$ (rule out $(W, t)$). If she chooses the latter, the next tentative outcome becomes $(W,t^+)$, and she is queried again about whether her type is higher than $t^+$. Thus, the two successive queries effectively partition her types into $\{\theta_i\leq t\}$, $\{\theta_i=t^+\}$, and $\{\theta_i>t^+\}$.  

The first two cells have the same implication for the winner set. Since bidder $i$ has a higher index than every bidder in $W$, she can enter the winner set only if her type is higher than $t^+$. The distinction between $\{\theta_i\leq t\}$ and $\{\theta_i=t^+\}$ can affect the final outcome only when every bidder outside $W\cup\{i\}$ has a type lower than $t^+$, in which case it determines whether the final outcome is $(W,t)$ or $(W,t^+)$. Therefore, this distinction will produce a contextual privacy violation for bidder $i$ if a subsequent bidder reports a type equal to or higher than $t^+$.

Nodes of this kind are not rare in $P^{AJ}$. They can arise for any consecutive types $t<t^+<\max\Theta$, and choosing not to rule out the tentative outcome by the active bidder $i$ with index $i < n - 1$ at such a node also leads to a node of this type. The counterexample provides a simple illustration. At the first node at which bidder $3$ is active in Figure~\ref{figajp}, only bidders $3$ and $4$, neither of whom has previously acted, can rule out the tentative outcome $(\{2\},1)$. If bidder $4$ subsequently reports a value of $3$, bidder $3$'s types $1$ and $2$ lead to the same final outcome and need not be distinguished. By contrast, at the corresponding node of $P^{EC}$ in Figure~\ref{figec}, bidder $3$'s types $1$ and $2$ are not separated by the query and will never be distinguished if bidder $4$ subsequently reports a value of $3$, thereby avoiding the contextual privacy violations for bidder $3$.

More generally, say that a query at a node elicits some information that affects only the price if it separates two types $\theta_i$ and $\theta_i'$ such that, for any profile $\boldsymbol{\theta}_{-i}$ of the other bidders' types consistent with that node, the outcomes $\phi(\theta_i,\boldsymbol{\theta}_{-i})$ and $\phi(\theta_i',\boldsymbol{\theta}_{-i})$ either coincide or differ only in price. As the Vickrey price is the highest value among the non-winners, such a query, if asked before the winner set is determined, may prove redundant following certain subsequent reports by other bidders. This suggests a winners-first approach to information elicitation: first collect the information needed to determine which bidders win, while postponing the elicitation of information that affects only the price until the winner set is fixed. The following exhaustive-challenge protocol adopts this approach, which generalizes the protocol $P^{EC}$ in Figure \ref{figec}.


\bigskip

\noindent \textbf{Definition of the Exhaustive-Challenge Protocol}

The formal definition and intuitive interpretation of our exhaustive-challenge protocol rely on the following notions. Fix a non-empty product set $\tilde{\boldsymbol{\Theta}}\subseteq\boldsymbol{\Theta}$, and write $\ell_i(\tilde{\boldsymbol{\Theta}})=\min\tilde{\Theta}_i$ and $u_i(\tilde{\boldsymbol{\Theta}})=\max\tilde{\Theta}_i$ for bidder $i$'s minimum and maximum possible values, respectively. The minimum determines the tentative winners and the price level, while the maximum determines which other bidders can challenge the tentative winner set.

\textit{Tentative winners.}
Rank bidders by their minimum possible values, breaking ties in favor of lower-indexed bidders. The tentative winner set $W(\tilde{\boldsymbol{\Theta}})$ consists of the first $k$ bidders in this ranking. Equivalently,
$$
W(\tilde{\boldsymbol{\Theta}})
=
\left\{
i\in N:
\left|
\left\{
j\in N:
\ell_j(\tilde{\boldsymbol{\Theta}})>\ell_i(\tilde{\boldsymbol{\Theta}})
\text{ or }
[\ell_j(\tilde{\boldsymbol{\Theta}})=\ell_i(\tilde{\boldsymbol{\Theta}})
\text{ and }j<i]
\right\}
\right|<k
\right\}.
$$

\textit{Price level.}
The price level is the lowest minimum possible value among the tentative winners:
$p(\tilde{\boldsymbol{\Theta}})=\min_{i\in W(\tilde{\boldsymbol{\Theta}})}\ell_i(\tilde{\boldsymbol{\Theta}})$.

\textit{Marginal and contested tentative winners.}
The tentative winners whose minimum possible values equal the price level are called \textit{marginal tentative winners}. The set is
$$
W^m(\tilde{\boldsymbol{\Theta}})
=
\{i\in W(\tilde{\boldsymbol{\Theta}}):
\ell_i(\tilde{\boldsymbol{\Theta}})=p(\tilde{\boldsymbol{\Theta}})\}.
$$
Among them, bidder $\max W^m(\tilde{\boldsymbol{\Theta}})$ has the lowest priority under the tie-breaking rule and is called the \textit{contested tentative winner}.

\textit{Potential and active challengers.}
A bidder outside the tentative winner set is a \textit{potential challenger} if her maximum possible value leaves open the possibility that she can displace the contested tentative winner. This occurs if her value may exceed the price level or if her value may equal the price level and her index is lower than that of the contested tentative winner. Thus, the set of potential challengers is 
$$
C(\tilde{\boldsymbol{\Theta}})
=
\left\{
j\in N\setminus W(\tilde{\boldsymbol{\Theta}}):
u_j(\tilde{\boldsymbol{\Theta}})>p(\tilde{\boldsymbol{\Theta}})
\text{ or }
[u_j(\tilde{\boldsymbol{\Theta}})=p(\tilde{\boldsymbol{\Theta}})
\text{ and }j<\max W^m(\tilde{\boldsymbol{\Theta}})]
\right\}.
$$
Whenever $C(\tilde{\boldsymbol{\Theta}})\neq\varnothing$, its lowest-indexed member is called the \textit{active challenger}.

At the initial node $\boldsymbol{\Theta}$, all bidders have the same minimum possible value $\min\Theta$. Hence, $W(\boldsymbol{\Theta})=\{1,\ldots,k\}$, $p(\boldsymbol{\Theta})=\min\Theta$, and $W^m(\boldsymbol{\Theta})=W(\boldsymbol{\Theta})$, so bidder $k$ is the contested tentative winner. Moreover, $C(\boldsymbol{\Theta})=\{k+1,\ldots,n\}$, and bidder $k+1$ is the active challenger.

The exhaustive-challenge protocol operates in two stages. The first stage determines the winner set. Once the winner set is fixed, a potentially non-trivial second stage determines the price.

\medskip

\noindent \textbf{Stage~1: determine the winner set.} Starting from the initial node $\boldsymbol{\Theta}$, the exhaustive-challenge protocol $P^{EC}$ determines the set of auction winners by inductively exhausting challengers. Formally, if there is any potential challenger at a node $\tilde{\boldsymbol{\Theta}}$, i.e., $C(\tilde{\boldsymbol{\Theta}})\neq\varnothing$, let $i=\min C(\tilde{\boldsymbol{\Theta}})$ be the active challenger, $t=p(\tilde{\boldsymbol{\Theta}})$ be the price level, and $m = \max W^m(\tilde{\boldsymbol{\Theta}})$ be the contested tentative winner. 

If $i> m$, ask the active challenger $i$ to choose between
$$
\{\theta_i\in\tilde{\Theta}_i:\theta_i\leq t\} \quad\text{(drop out)}
\quad\text{and}\quad
\{\theta_i\in\tilde{\Theta}_i:\theta_i>t\} \quad\text{(stay in)}.
$$

If $i < m$, ask the active challenger $i$ to choose between
$$
\{\theta_i\in\tilde{\Theta}_i:\theta_i<t\} \quad\text{(drop out)}
\quad\text{and}\quad
\{\theta_i\in\tilde{\Theta}_i:\theta_i\geq t\} \quad\text{(stay in)}.$$


After the active challenger makes her decision, the price level, the set of tentative winners and potential challengers are updated at the immediate successor node. The process continues until no potential challenger exists, at which point the set of tentative winners becomes final. \hfill $\square$

\medskip

Before introducing the second stage, we make some key observations about the above winner determination process through exhaustive challenge. These observations clearly hold at the minimum price level and continue to hold, by induction, as the protocol proceeds. For a price level $t<\max\Theta$, let $t^+$ be the lowest element of $\Theta$ that is higher than $t$. Similarly, for a price level $t>\min\Theta$, let $t^-$ be the highest element of $\Theta$ that is lower than $t$.

\begin{observation}
    \label{obs:main}
    At any node in Stage~1 at price level $t$, we have the following.
    \begin{enumerate}
    \item The active challenger and the tentative winners are always the lowest-indexed $k + 1$ remaining bidders, i.e., bidders who have not chosen to drop out; and all other remaining bidders have never acted before this node.
    \item The indices of marginal tentative winners are consecutive among the remaining bidders' indices, as are those of non-marginal tentative winners (if any), with the indices of marginal tentative winners being lower.
    \item Suppose $t<\max\Theta$. If the active challenger stays in, she replaces the contested tentative winner, who in turn becomes the next active challenger. The price level rises to $t^+$ if the contested tentative winner was the lowest-indexed remaining bidder and otherwise remains at $t$. If the active challenger drops out, the tentative winner set and price level remain unchanged. After this drop-out action, if at least one remaining bidder is outside the tentative winner set, the lowest-indexed such bidder, who has not previously acted, becomes the next active challenger; otherwise, Stage~1 terminates.
    \item If this node is an initial node at price level $t>\min \Theta$, i.e., its preceding node has price level $t^-$, all tentative winners are marginal. This is the only situation in which the active challenger $i$ has an index lower than the contested tentative winner $m$, where $i$ also has the lowest index among the remaining bidders and has revealed that her type belongs to $\{\theta_i\in \Theta:\theta_i \geq t^-\}$.
    \item Suppose $t=\max\Theta$. The considered Stage~1 node must be an initial node at price level $\max \Theta$. Stage~1 terminates after either action by the active challenger. 
\end{enumerate}
\end{observation}

\noindent \textbf{Stage~2: determine the final price.} Let $\tilde{\boldsymbol{\Theta}}$ be the first node on a path at which no potential challenger remains, so the winner set $W=W(\tilde{\boldsymbol{\Theta}})$ is determined. Write its associated price level as $t=p(\tilde{\boldsymbol{\Theta}})$.

\medskip

\noindent \textit{Case 1.} If $t=\min\Theta$, or if at least one challenger has chosen to stay in at price level $t$ before $\tilde{\boldsymbol{\Theta}}$, let $\tilde{\boldsymbol{\Theta}}$ be a terminal node with outcome $(W,t)$.

\medskip

In the remaining two cases, suppose that $t>\min\Theta$ and every challenger who has acted at price level $t$ has dropped out. Let $i$ be the first active challenger at price level $t$, and let $D$ be the set of bidders $j\notin W\cup\{i\}$ who have never acted at any price level lower than $t$ along the path to $\tilde{\boldsymbol{\Theta}}$. By the observations above, either $D=\varnothing$ or $D=\{l,\ldots,n\}$ for some $l\leq n$.

\medskip

\noindent \textit{Case 2.} If $D=\varnothing$, let $\tilde{\boldsymbol{\Theta}}$ be a terminal node with outcome $(W,t^-)$. 

\medskip

\noindent \textit{Case 3.} If $D=\{l,\ldots,n\}\neq\varnothing$, the protocol asks the bidders in $D$ in increasing index order to choose between $\{t\}$ and $\{\theta \in \Theta: \theta < t\}$. If any bidder chooses the former, the protocol terminates immediately with outcome $(W,t)$; if every bidder chooses the latter, the protocol terminates with outcome $(W,t^-)$. \hfill $\square$

\medskip

\begin{proposition}
\label{prop}
For any admissible choice of the number of bidders $n$, the number of items $k$, and the type space $\Theta$, the exhaustive-challenge protocol
\begin{enumerate}
    \item computes the $k$-item Vickrey auction rule;
    \item is more contextually private than the ascending-join protocol, and is strictly more contextually private if $|\Theta|\geq3$ and $n\geq k+3$; and
    \item is maximally contextually private.
\end{enumerate}
\end{proposition}

\appendix
\clearpage
{\centering\LARGE{Appendix}\par}
\vspace*{0.5cm}
\section{Proof of the Proposition}
\label{sec:proof}
We first provide some detailed observations about the information transmitted in Stage~1. These observations, which parallel Observation~\ref{obs:main}, will be used throughout.
\begin{observation}
    \label{obs:proof}
Let $\tilde{\boldsymbol{\Theta}}$ be a Stage~1 node with price level $t$ and active challenger $i$. Then the information revealed so far has the following form.
\begin{enumerate}
\item For any marginal tentative winner $j\in W^m(\tilde{\boldsymbol{\Theta}})$, $\tilde{\Theta}_j=\{\theta_j\in\Theta:\theta_j\geq t\}$.
 
\item For any non-marginal tentative winner $j$, $\tilde{\Theta}_j=\{\theta_j\in\Theta:\theta_j>t\}$.

\item For any potential challenger $j\in C(\tilde{\boldsymbol{\Theta}})\setminus\{i\}$, $\tilde{\Theta}_j=\Theta$ and $j> \max W(\tilde{\boldsymbol{\Theta}})$.

\item For any bidder $j\notin W(\tilde{\boldsymbol{\Theta}})\cup C(\tilde{\boldsymbol{\Theta}})$, $\tilde{\Theta}_j=\{\theta_j\in\Theta:\theta_j\leq t'\}$ or $\tilde{\Theta}_j=\{t'\}$ for some $t' \leq t$.
\end{enumerate}

Suppose, moreover, that $\tilde{\boldsymbol{\Theta}}$ is an initial node at a price level $t>\min\Theta$, i.e., its preceding node is at a lower price level. Then, every tentative winner is marginal, the active challenger $i$ satisfies $
\tilde{\Theta}_{i}=\{\theta_i\in\Theta:\theta_i\geq t^-\}
$, and this is the only case where $i$ has a lower index than the contested tentative winner. Specifically, $i$ has the lowest index among the remaining bidders in this case.
\end{observation}

We also introduce some auxiliary notions and a lemma that will be used throughout. For any nodes $\tilde{\boldsymbol{\Theta}}$ and $\tilde{\boldsymbol{\Theta}}'$ in a partitional protocol, say that $\tilde{\boldsymbol{\Theta}}$ is a successor of $\tilde{\boldsymbol{\Theta}}'$ (or $\tilde{\boldsymbol{\Theta}}'$ is a predecessor of $\tilde{\boldsymbol{\Theta}}$) if $\tilde{\boldsymbol{\Theta}} \subsetneq \tilde{\boldsymbol{\Theta}}'$; $\tilde{\boldsymbol{\Theta}}$ is moreover an immediate successor of $\tilde{\boldsymbol{\Theta}}'$ if there is no other node $\tilde{\boldsymbol{\Theta}}''$ in this protocol such that $\tilde{\boldsymbol{\Theta}} \subsetneq \tilde{\boldsymbol{\Theta}}'' \subsetneq \tilde{\boldsymbol{\Theta}}'$.

Let $\Pi$ and $\Pi'$ be two partitions of $\boldsymbol{\Theta}$. Say $\Pi$ is finer than $\Pi'$ if for any cell $\boldsymbol{R} \in \Pi$, there is a cell $\boldsymbol{R}' \in \Pi'$ with $\boldsymbol{R} \subseteq \boldsymbol{R}'$.

\begin{lemma}
    Let $P$ and $P'$ be two partitional protocols computing $\phi$. If $P$ induces a finer partition than $P'$, then $P'$ is more contextually private than $P$.
    \label{lemmapartition}
\end{lemma}

\begin{proof}
    Since the final partition induced by $P$ is finer than that induced by $P'$, every pair of type profiles distinguished by $P'$ is also distinguished by $P$. Hence, for any $(\boldsymbol{\theta},i)\in\Gamma(P')$, the other type profile $\boldsymbol{\theta}'$ that gives rise to this contextual privacy violation is also distinguished from $\boldsymbol{\theta}$ by $P$. Because both protocols compute $\phi$, it follows that $(\boldsymbol{\theta},i)\in\Gamma(P)$. Thus, $\Gamma(P')\subseteq\Gamma(P)$.
\end{proof}

\subsection{Proof of the First Statement}

\begin{lemma}
    Any $\boldsymbol{\theta} \in \boldsymbol{\Theta}$ falls in a terminal node of $P^{EC}$ at which the winners are the $k$-item Vickrey auction winners $W^{\phi}(\boldsymbol{\theta})$.
    \label{lemmaecw}
\end{lemma}

\begin{proof}
We can apply our definitions of tentative winners, price level, and potential challengers to any node $\tilde{\boldsymbol{\Theta}}$ in any protocol $P$ computing $\phi$. If the set of potential challengers $C(\tilde{\boldsymbol{\Theta}})$ at a node $\tilde{\boldsymbol{\Theta}}$ in $P$ is empty, then for any bidder $j\in N\setminus W(\tilde{\boldsymbol{\Theta}})$, either $u_j(\tilde{\boldsymbol{\Theta}}) < p(\tilde{\boldsymbol{\Theta}}) = \min_{i\in W(\tilde{\boldsymbol{\Theta}})}\ell_i(\tilde{\boldsymbol{\Theta}})$ or $u_j(\tilde{\boldsymbol{\Theta}}) = p(\tilde{\boldsymbol{\Theta}})$ with $j > \max W^m(\tilde{\boldsymbol{\Theta}})$. This implies $W(\tilde{\boldsymbol{\Theta}})=W^{\phi}(\boldsymbol{\theta})$ for any $\boldsymbol{\theta} \in \tilde{\boldsymbol{\Theta}}$. It therefore suffices to show that the exhaustive-challenge protocol $P^{EC}$ will always reach a node at which no potential challenger remains.

At any node in Stage~1 of $P^{EC}$, the active challenger either raises her minimum possible value by staying in the auction or permanently rules herself out as a potential challenger or tentative winner by dropping out. Since the type space is finite and Stage~1 continues whenever a potential challenger remains, $P^{EC}$ must eventually reach a node at which either (i) exactly $n-k$ bidders have dropped out or (ii) the $k$ lowest-indexed remaining bidders have revealed that their types equal $\max\Theta$. In either case, there is no potential challenger. Therefore, $P^{EC}$ always selects the $k$-item Vickrey auction winners.
\end{proof}

\begin{lemma}
    \label{lemmaecp}
    Any $\boldsymbol{\theta} \in \boldsymbol{\Theta}$ falls in a terminal node of $P^{EC}$ at which the final price is the $k$-item Vickrey auction price $t^{\phi}(\boldsymbol{\theta})$.
\end{lemma}

\begin{proof}
    Fix an arbitrary $\boldsymbol{\theta}\in\boldsymbol{\Theta}$. Let $\tilde{\boldsymbol{\Theta}}$ be the first node of $P^{EC}$ with $\boldsymbol{\theta}\in \tilde{\boldsymbol{\Theta}}$ at which the winner set $W$ is determined, and let its price level be $t$. Since $C(\tilde{\boldsymbol{\Theta}})=\varnothing$, Lemma~\ref{lemmaecw} implies that $W=W^{\phi}(\boldsymbol{\theta})$ and that $\theta_j\leq t$ for every $j\notin W$. It therefore suffices to show that Stage~2 selects the highest losing value $\max_{j\notin W}\theta_j=t^{\phi}(\boldsymbol{\theta}) \leq t$ as the final price, which is obvious when $t=\min\Theta$. Next, we consider three cases when $t>\min \Theta$.
    
    \textit{Case 1.} Suppose that some challenger $i$ stays in at price level $t$ at a predecessor $\tilde{\boldsymbol{\Theta}}'$ of $\tilde{\boldsymbol{\Theta}}$. In this case, $\tilde{\boldsymbol{\Theta}}$ is a terminal node with price $t$. To see $t^{\phi}(\boldsymbol{\theta})=t$, notice that immediately after bidder $i$'s stay-in action, the $k$ tentative winners at $\tilde{\boldsymbol{\Theta}}'$ and bidder $i$ all have possible values equal to or higher than $t$. Since only $k$ of these $k+1$ bidders can be final winners, at least one is a final loser. The highest losing value cannot exceed $t$ and hence equals $t$.
    
    For Cases~2 and~3, suppose no challenger stays in at price level $t$ along the path to $\tilde{\boldsymbol{\Theta}}$. Let $i$ be the first active challenger at price level $t$, and let $D$ be the set of bidders $j\notin W\cup\{i\}$ who have never acted at any price level below $t$ along the path to $\tilde{\boldsymbol{\Theta}}$. By Observation~\ref{obs:proof}, at $\tilde{\boldsymbol{\Theta}}$, bidder $i$'s value is $t^-$, every bidder in $D$ (if any) has possible values $\{\theta \in \Theta: \theta \leq t\}$, and every bidder outside $W\cup D\cup\{i\}$ has possible values lower than $t$.
    
    \textit{Case 2.} Suppose $D=\varnothing$. In this case, $\tilde{\boldsymbol{\Theta}}$ is a terminal node with price $t^-$, and $t^{\phi}(\boldsymbol{\theta})$ equals exactly bidder $i$'s value $t^-$.
    
    \textit{Case 3.} Suppose $D \neq \varnothing$. Then, bidders in $D$ will be asked in sequence whether their values equal $t$. If $\theta_j=t$ for some bidder $j \in D$, then $t^{\phi}(\boldsymbol{\theta})=t$, and the chosen type profile $\boldsymbol{\theta}$ falls in a terminal node with price $t$ after an affirmative answer from some bidder in $D$. Otherwise, $t^{\phi}(\boldsymbol{\theta})=\theta_i=t^-$, and $\boldsymbol{\theta}$ falls in a terminal node with price $t^-$ after negative answers from all bidders in $D$.
   
    Thus, in every case, Stage~2 selects the $k$-item Vickrey auction price.
    \end{proof}

The first statement of the proposition is proved by lemmas \ref{lemmaecw} and \ref{lemmaecp}.

\subsection{Proof of the Second Statement}
Write $\Pi^{AJ}=\Pi(P^{AJ})$ and $\Pi^{EC}=\Pi(P^{EC})$. We prove that $\Pi^{AJ}$ is finer than $\Pi^{EC}$, and thus $P^{EC}$ is more contextually private than $P^{AJ}$ by Lemma~\ref{lemmapartition}. For each complete path of $P^{AJ}$ to some terminal node $\boldsymbol{R}^{AJ}$, the proof constructs a complete path of $P^{EC}$ to a terminal node $\boldsymbol{R}^{EC}$ with $\boldsymbol{R}^{AJ} \subseteq \boldsymbol{R}^{EC}$. Usually, the two protocols ask the same bidder the same question. Specifically, the two paths coincide at the lowest price level and at the beginning of each higher price level, where the price level refers to that in $P^{EC}$. The divergence happens if and only if the active bidder drops out at a new price level in both paths. After every such divergence, we either find $\boldsymbol{R}^{EC}$ at the same price level, or return to two nodes at the next price level at which the two protocols again ask the same question.

Call non-terminal nodes $\tilde{\boldsymbol{\Theta}}^{AJ}$ of $P^{AJ}$ and $\tilde{\boldsymbol{\Theta}}^{EC}$ of $P^{EC}$ with $\tilde{\boldsymbol{\Theta}}^{AJ} \subseteq \tilde{\boldsymbol{\Theta}}^{EC}$ \emph{synchronous} if the same bidder is active and has the same available actions at both nodes and, following either common action, the two immediate successors are either both terminal or have the same active bidder with the same available actions. For any node $\tilde{\boldsymbol{\Theta}}^{AJ}$ of $P^{AJ}$, we define tentative winners $W(\tilde{\boldsymbol{\Theta}}^{AJ})$, marginal tentative winners $W^m(\tilde{\boldsymbol{\Theta}}^{AJ})$, potential challengers $C(\tilde{\boldsymbol{\Theta}}^{AJ})$, and price level $p(\tilde{\boldsymbol{\Theta}}^{AJ})$ in the same way as for $P^{EC}$. In our construction, for two synchronous nodes, all these items coincide.

\begin{lemma}
\label{lemmasync}
Let $\tilde{\boldsymbol{\Theta}}^{AJ}$ be a non-terminal node of $P^{AJ}$ and let $\tilde{\boldsymbol{\Theta}}^{EC}$ be a Stage~1 node of $P^{EC}$ such that $\tilde{\boldsymbol{\Theta}}^{AJ}\subseteq\tilde{\boldsymbol{\Theta}}^{EC}$. Suppose they satisfy two conditions:

(i) $\tilde{\Theta}^{AJ}_i=\tilde{\Theta}^{EC}_i$ for every remaining bidder $i$ at $\tilde{\boldsymbol{\Theta}}^{EC}$, and 

(ii) there is a bidder $j\notin W(\tilde{\boldsymbol{\Theta}}^{EC})$ such that $\ell_j(\tilde{\boldsymbol{\Theta}}^{AJ})=\ell_j(\tilde{\boldsymbol{\Theta}}^{EC})=p(\tilde{\boldsymbol{\Theta}}^{EC})$. 

\noindent Write $p=p(\tilde{\boldsymbol{\Theta}}^{EC})$. Then,
\begin{enumerate}
\item the two nodes are synchronous;
\item following any common action, if the two immediate successors are still at price level $p$, they again satisfy conditions (i) and (ii); if the two immediate successors are at price level $p^+$, they satisfy condition (i).
\end{enumerate}
\end{lemma}

\begin{proof}
Take $\tilde{\boldsymbol{\Theta}}^{AJ}$ and $\tilde{\boldsymbol{\Theta}}^{EC}$ that satisfy the conditions in the lemma. By condition (i) and $\tilde{\boldsymbol{\Theta}}^{AJ} \subseteq \tilde{\boldsymbol{\Theta}}^{EC}$, they share the same tentative winner set $W=W(\tilde{\boldsymbol{\Theta}}^{AJ})=W(\tilde{\boldsymbol{\Theta}}^{EC})$, marginal tentative winner set $W^m=W^m(\tilde{\boldsymbol{\Theta}}^{AJ})=W^m(\tilde{\boldsymbol{\Theta}}^{EC})$, potential challenger set $C=C(\tilde{\boldsymbol{\Theta}}^{AJ})=C(\tilde{\boldsymbol{\Theta}}^{EC})$, and price level $p=p(\tilde{\boldsymbol{\Theta}}^{AJ})=p(\tilde{\boldsymbol{\Theta}}^{EC})$. Write $i=\min C$ and $m=\max W^m$ as the active challenger and the contested tentative winner in $P^{EC}$, respectively.

We first show that $i>m$. If $i<m$, by Observation~\ref{obs:proof}, then $\tilde{\boldsymbol{\Theta}}^{EC}$ is the first node at some price level $p>\min\Theta$. At such a node, every bidder $j$ outside $W$ satisfies $\ell_j(\tilde{\boldsymbol{\Theta}}^{EC})<p$, contradicting the assumed existence of bidder $j$ with $\ell_j(\tilde{\boldsymbol{\Theta}}^{EC})=p$. Hence $i>m$. Since $i\in C$, this also implies $u_i(\tilde{\boldsymbol{\Theta}}^{EC})>p$ and therefore $p<\max\Theta$.

We next show that $(W,p)$ is the tentative outcome $\min \phi(\tilde{\boldsymbol{\Theta}}^{AJ})$ that $P^{AJ}$ verifies at $\tilde{\boldsymbol{\Theta}}^{AJ}$. Let $\boldsymbol{\theta}^*=(\min \tilde{\Theta}^{AJ}_j)_{j \in N}$. The bidders in $W$ are the $k$ highest-type bidders in $\boldsymbol{\theta}^*$ under the tie-breaking rule. Since their types are at least $p$ and $\theta_j^*=p$ for some $j\notin W$, we have $\phi(\boldsymbol{\theta}^*)=(W,p)$. The same $k+1$ bidders have types at least $p$ at every profile in $\tilde{\boldsymbol{\Theta}}^{AJ}$, so no feasible outcome has price lower than $p$. 

To continue, we prove that $W$ is the minimum possible winner set at price $p$. Suppose, to the contrary, that $\phi(\boldsymbol{\theta})=(W',p)$ for some $\boldsymbol{\theta}\in\tilde{\boldsymbol{\Theta}}^{AJ}$ and some $W'<W$. At any profile in $\tilde{\boldsymbol{\Theta}}^{AJ}$ whose outcome has price $p$, only bidders in $W\cup C$ can be winners. Because every bidder in $C\setminus\{i\}$ has a higher index than every bidder in $W$, replacing members of $W$ only with bidders in $C\setminus\{i\}$ cannot yield $W'<W$. Hence, $W'<W$ requires bidder $i$ to belong to $W'$. Since $i>m$, this can occur only if bidder $i$ displaces a non-marginal tentative winner $j\in W$ with $j>i$. But every such bidder $j$ has minimum possible value $p^+$, so if she is not a winner, the price must be at least $p^+$. This contradicts the supposition that the price is $p$. Hence, $\min\phi(\tilde{\boldsymbol{\Theta}}^{AJ})=(W,p)$.

It remains to show that the active bidder and her actions coincide at $\tilde{\boldsymbol{\Theta}}^{AJ}$ and $\tilde{\boldsymbol{\Theta}}^{EC}$, and also coincide at the immediate successors if the same action is chosen at the two nodes. At $\tilde{\boldsymbol{\Theta}}^{AJ}$, only bidders in $C$ can rule out the tentative outcome $(W,p)$ with their information alone, thus the active bidder is $i=\min C$. Since $i>m$, at both $\tilde{\boldsymbol{\Theta}}^{AJ}$ and $\tilde{\boldsymbol{\Theta}}^{EC}$, bidder $i$ chooses whether her type is higher than $p$.

\medskip

\noindent (i) If bidder $i$ chooses no, both protocols either terminate with outcome $(W,p)$, or ask the lowest-indexed bidder in $C \setminus \{i\}$ whether her type exceeds $p$. 

\noindent (ii) Suppose bidder $i$ chooses yes. Then at the immediate successor, $P^{AJ}$ verifies the tentative outcome $(W\cup \{i\} \setminus \{m\},p)$ by asking bidder $m$ whether her value exceeds $p$. At the immediate successor of $\tilde{\boldsymbol{\Theta}}^{EC}$, if the price level remains $p$, bidder $m$ chooses whether her type exceeds $p$; if the price level increases to $p^+$, bidder $m$ still chooses whether her type exceeds $p$ since this is an initial node of price level $p^+$.

\medskip

We have shown the first part of the lemma. For the second part, consider the successors of $\tilde{\boldsymbol{\Theta}}^{AJ}$ and $\tilde{\boldsymbol{\Theta}}^{EC}$ following the same action. It is immediate that they satisfy condition~(i).

Suppose the price level remains $p$ and let $j$ be a bidder for which $\tilde{\boldsymbol{\Theta}}^{AJ}$ and $\tilde{\boldsymbol{\Theta}}^{EC}$ satisfy condition~(ii). At the two successors following bidder $i$'s drop-out action, the common tentative winner set $W$ and the lowest possible type of bidder $j$ are unchanged, so condition~(ii) is preserved. Following bidder $i$'s stay-in action, bidder $m$ is displaced from the tentative winner set at both successors. Since $m$ was a marginal tentative winner before bidder $i$'s stay-in action, her minimum possible type is $p$, for which the two successors satisfy condition~(ii).

Suppose instead that the price level increases to $p^+$. The two successors satisfy condition~(i), but not condition~(ii), since every bidder whose minimum possible type is $p^+$ belongs to the tentative winner set at an initial node of price level $p^+$ in $P^{EC}$.
\end{proof}

\begin{lemma}
    \label{lemmaecaj}
    $P^{AJ}$ induces a finer final partition than $P^{EC}$.
    \end{lemma}
    
    \begin{proof}
    We construct a map $F:\Pi^{AJ}\to\Pi^{EC}$ such that $\boldsymbol{R}^{AJ}\subseteq F(\boldsymbol{R}^{AJ})$ for every $\boldsymbol{R}^{AJ}\in\Pi^{AJ}$. Fix $\boldsymbol{R}^{AJ}\in\Pi^{AJ}$ and follow its unique path in $P^{AJ}$. The construction alternates between synchronous pairs, to which Lemma~\ref{lemmasync} applies, and pairs at the beginning of a new price level, which we analyze separately.
    
    We begin at the initial nodes of the two protocols. They both equal $\boldsymbol{\Theta}$ and satisfy the conditions of Lemma~\ref{lemmasync}: bidder $k+1\notin W(\boldsymbol{\Theta})$ has minimum possible type $p(\boldsymbol{\Theta})=\min\Theta$. Thus, the construction begins from a synchronous pair.
    
    At any synchronous pair satisfying the conditions of Lemma~\ref{lemmasync}, let the active bidder take in $P^{EC}$ the action taken on the path to $\boldsymbol{R}^{AJ}$. By Lemma~\ref{lemmasync}, the two immediate successors are in one of the following three situations:
    \begin{enumerate}
    \item both are terminal;
    \item they again satisfy the conditions of Lemma~\ref{lemmasync} at the same price level;
    \item they are at the same new price level and satisfy condition (i) in Lemma~\ref{lemmasync}.
    \end{enumerate}
    In the first situation, define $F(\boldsymbol{R}^{AJ})$ to be the terminal successor in $P^{EC}$. In the second, continue from the new synchronous pair. It therefore remains to describe the continuation from any pair in the third situation. 
    
    Let $\tilde{\boldsymbol{\Theta}}^{AJ}\subseteq\tilde{\boldsymbol{\Theta}}^{EC}$ be such a pair in the third situation at price level $t^+>\min \Theta$, where $\tilde{\boldsymbol{\Theta}}^{EC}$ must be in Stage~1. Let $W$ and $C$ denote their common set of tentative winners and common set of potential challengers, respectively. Write $j^0=\min C$, and let $D=\{j^1,\ldots,j^q\}$, listed in increasing index order and possibly empty, be the set of bidders outside $W\cup\{j^0\}$ who have never acted before $\tilde{\boldsymbol{\Theta}}^{EC}$. When $D \neq \varnothing$, we have $\max W < j^1$ and $j^q=n$. By the information revealed at $\tilde{\boldsymbol{\Theta}}^{EC}$ and condition (i) in Lemma~\ref{lemmasync}, the information revealed at $\tilde{\boldsymbol{\Theta}}^{AJ}$ is as follows: $\tilde{\Theta}^{AJ}_{j}=\{\theta \in \Theta: \theta \geq t^+\}$ for any $j \in W$, $\tilde{\Theta}^{AJ}_{j^0}=\{\theta \in \Theta: \theta \geq t\}$, $\tilde{\Theta}^{AJ}_{j^r}=\Theta$ for any $j^r \in D$, and $\max \tilde{\Theta}^{AJ}_{l} \leq t$ for any other bidder $l$. Hence, the tentative outcome at $\tilde{\boldsymbol{\Theta}}^{AJ}$ verified by $P^{AJ}$ is $(W,t)$, and bidder $j^0$ chooses between $\{t\}$ and $\{\theta\in\Theta:\theta\geq t^+\}$ at both $\tilde{\boldsymbol{\Theta}}^{AJ}$ and $\tilde{\boldsymbol{\Theta}}^{EC}$. 
       
    Suppose first that bidder $j^0$ chooses $\{\theta\in\Theta:\theta\geq t^+\}$ at $\tilde{\boldsymbol{\Theta}}^{AJ}$ along the path to $\boldsymbol{R}^{AJ}$. Let her take the same action at $\tilde{\boldsymbol{\Theta}}^{EC}$. If $t^+<\max\Theta$, the two successors satisfy both conditions in Lemma~\ref{lemmasync}. The construction therefore returns to a synchronous pair. If $t^+=\max\Theta$, both protocols terminate with outcome $(W\cup\{j^0\}\setminus\{\max W\},t^+)$, and the resulting terminal node of $P^{EC}$ is defined to be $F(\boldsymbol{R}^{AJ})$.
    
    Suppose instead that bidder $j^0$ chooses $\{t\}$ at $\tilde{\boldsymbol{\Theta}}^{AJ}$. If $D=\varnothing$, both protocols terminate with outcome $(W,t)$, and the resulting terminal node of $P^{EC}$ is defined to be $F(\boldsymbol{R}^{AJ})$. Suppose henceforth that $D\neq\varnothing$. Since the tentative outcome in $P^{AJ}$ remains $(W,t)$, $P^{AJ}$ will ask bidders in $D$ in increasing index order to choose between $\{\theta\in\Theta:\theta \leq t\}$ and $\{\theta\in\Theta:\theta \geq t^+\}$, until all choose the former or one chooses the latter. The continuation to $\boldsymbol{R}^{AJ}$ must lead to one of the following three events.
    
    \medskip
    
    \noindent\textit{Event 1: every bidder in $D$ chooses $\{\theta\in\Theta:\theta\leq t\}$, so $P^{AJ}$ terminates with outcome $(W,t)$.} We construct a continuation starting from $\tilde{\boldsymbol{\Theta}}^{EC}$ in two cases. Let bidder $j^0$ choose $\{t\}$ at $\tilde{\boldsymbol{\Theta}}^{EC}$. (i) If $t^+=\max\Theta$, $P^{EC}$ enters Stage~2, and let every bidder in $D$ choose $\{\theta\in\Theta:\theta\leq t\}$. (ii) If $t^+<\max\Theta$, let every bidder in $D$ first choose $\{\theta\in\Theta:\theta\leq t^+\}$ in Stage~1, and then choose $\{\theta\in\Theta:\theta\leq t\}$ in Stage~2. The resulting terminal node $\boldsymbol{R}^{EC}$ has outcome $(W,t)$ and contains $\boldsymbol{R}^{AJ}$. Set $F(\boldsymbol{R}^{AJ})=\boldsymbol{R}^{EC}$.
    
    \medskip

    For the remaining events, suppose bidder $j^r$ is the first bidder in $D$ who chooses $\{\theta\in\Theta:\theta\geq t^+\}$ along the path to $\boldsymbol{R}^{AJ}$. 
    
    If $t^+=\max\Theta$, $P^{AJ}$ terminates with outcome $(W,t^+)$ by bidder $j^r$'s action. For this case, let $j^0$ choose $\{t\}$ at $\tilde{\boldsymbol{\Theta}}^{EC}$ which opens Stage~2, then let $j^1,\ldots,j^{r-1}$ choose $\{\theta\in\Theta:\theta\leq t\}$, and finally let $j^r$ choose $\{t^+\}$. The resulting terminal node $\boldsymbol{R}^{EC}$ has outcome $(W,t^+)$ and contains $\boldsymbol{R}^{AJ}$. Set $F(\boldsymbol{R}^{AJ})=\boldsymbol{R}^{EC}$.
    
    If $t^+<\max\Theta$, $P^{AJ}$ will query $j^r,\ldots,j^q$ in increasing index order about whether their values exceed $t^+$ to verify the tentative outcome $(W,t^+)$. For bidder $j^r$, the two choices are $\{t^+\}$ and $\{\theta\in\Theta:\theta>t^+\}$; for each other bidder, the choices are $\{\theta\in\Theta:\theta \leq t^+\}$ and $\{\theta\in\Theta:\theta>t^+\}$. The following two events assume $t^+<\max\Theta$.

    \medskip
    
    \noindent\textit{Event 2: no bidder among $j^r,\ldots,j^q$ chooses $\{\theta\in\Theta:\theta>t^+\}$, thus $P^{AJ}$ terminates with outcome $(W,t^+)$.} Let bidder $j^0$ choose $\{t\}$ at $\tilde{\boldsymbol{\Theta}}^{EC}$, and let every bidder in $D$ choose $\{\theta\in\Theta:\theta\leq t^+\}$ in Stage~1. In Stage~2, let bidders $j^1,\ldots,j^{r-1}$ choose $\{\theta\in\Theta:\theta\leq t\}$ and let bidder $j^r$ choose $\{t^+\}$. The resulting terminal node $\boldsymbol{R}^{EC}$ has outcome $(W,t^+)$ and contains $\boldsymbol{R}^{AJ}$, so set $F(\boldsymbol{R}^{AJ})=\boldsymbol{R}^{EC}$.
    
    \medskip
    
    \noindent\textit{Event 3: some bidder among $j^r,\ldots,j^q$ chooses $\{\theta\in\Theta:\theta>t^+\}$ along the path to $\boldsymbol{R}^{AJ}$.} Let $j^h$ be the first bidder who chooses $\{\theta\in\Theta:\theta>t^+\}$, and let $\tilde{\boldsymbol{\Theta}}^{AJ'}$ be the node in $P^{AJ}$ immediately after this action.
    
    Starting from $\tilde{\boldsymbol{\Theta}}^{EC}$, let bidder $j^0$ choose $\{t\}$, let every bidder in $D$ preceding $j^h$ choose $\{\theta\in\Theta:\theta\leq t^+\}$, and let bidder $j^h$ choose $\{\theta\in\Theta:\theta>t^+\}$. These actions lead to a successor $\tilde{\boldsymbol{\Theta}}^{EC'}$ of $\tilde{\boldsymbol{\Theta}}^{EC}$ with $\tilde{\boldsymbol{\Theta}}^{AJ'} \subseteq \tilde{\boldsymbol{\Theta}}^{EC'}$. $\tilde{\boldsymbol{\Theta}}^{AJ'}$ and $\tilde{\boldsymbol{\Theta}}^{EC'}$ differ only in coordinates of bidders who have already dropped out before $\tilde{\boldsymbol{\Theta}}^{EC'}$, thus satisfy condition (i) in Lemma~\ref{lemmasync}.
    
    If the number of items $k\geq2$, $\tilde{\boldsymbol{\Theta}}^{AJ'}$ and $\tilde{\boldsymbol{\Theta}}^{EC'}$ also satisfy condition (ii) in Lemma~\ref{lemmasync}, since the price level remains $t^+$ and the previous tentative winner $\max W$ displaced by $j^h$ has minimum possible type $t^+$ at both nodes. The construction returns to a synchronous pair.
    
    If $k=1$, bidder $j^h$'s action raises the price level. $\tilde{\boldsymbol{\Theta}}^{AJ'}$ and $\tilde{\boldsymbol{\Theta}}^{EC'}$ are a pair in situation $3$ at the same new price level. The continuation from such a pair can be applied again.
    
    \medskip

    Since the protocols have finite depth, the construction eventually reaches one of the terminal cases above. It therefore defines $F(\boldsymbol{R}^{AJ})\in\Pi^{EC}$ such that $\boldsymbol{R}^{AJ}\subseteq F(\boldsymbol{R}^{AJ})$. Since $\boldsymbol{R}^{AJ}$ was arbitrary, every cell of $\Pi^{AJ}$ is contained in a cell of $\Pi^{EC}$. Hence $\Pi^{AJ}$ is finer than $\Pi^{EC}$.
    \end{proof}

\begin{lemma}
    \label{lemmastrict}
    If $|\Theta|\geq3$ and $n\geq k+3$, then $\Gamma(P^{AJ}) \setminus \Gamma(P^{EC}) \neq \varnothing$.
  \end{lemma}

        \begin{proof}
        Let $v_0<v_1<v_2$ be the three lowest elements of $\Theta$. Set $W=\{2,\ldots,k+1\}$, $i=k+2$, and $h=k+3$. Consider two type profiles $\boldsymbol{\theta}$ and $\boldsymbol{\theta}'$ that differ only in bidder $i$'s type. Set $\theta_j=\theta_j'=v_1$ for every $j\in W$, $\theta_h=\theta_h'=v_2$, $\theta_i=v_0$, and $\theta_i'=v_1$, and assign value $v_0$ to every remaining bidder at both profiles.
        
        At either profile, bidder $h$ and the bidders in $W\setminus\{k+1\}$ are the winners, while bidder $k+1$ is a non-winner with value $v_1$. Therefore, $$\phi(\boldsymbol{\theta})=\phi(\boldsymbol{\theta}')=\bigl((W\setminus\{k+1\})\cup\{h\},v_1\bigr).$$
        
        Consider first the truth-telling plays in $P^{AJ}$. Starting from the initial node, bidders $k+1,k,\ldots,2$ are queried in this order and each chooses $\{\theta \in\Theta:\theta \geq v_1\}$. Bidder $1$ then chooses $\{v_0\}$. The protocol thereby reaches a node with tentative outcome $(W,v_0)$ at which bidder $i$ is active. She chooses between $\{v_0\}$ and $\{\hat{\theta}_i\in\Theta:\hat{\theta}_i\geq v_1\}$. At $\boldsymbol{\theta}$ she chooses the former, whereas at $\boldsymbol{\theta}'$ she chooses the latter. Hence, $P^{AJ}$ distinguishes $\boldsymbol{\theta}$ and $\boldsymbol{\theta}'$. Since these profiles have the same outcome, $(\boldsymbol{\theta},i)\in\Gamma(P^{AJ})$.
        
        Now consider the truth-telling plays in $P^{EC}$. At price level $v_0$, bidders $k+1,k,\ldots,2$ successively stay in by choosing $\{\theta\in\Theta:\theta \geq v_1\}$. Bidder $2$'s stay-in action raises the price level to $v_1$, after which bidder $1$ drops out by choosing $\{v_0\}$. At the resulting node, the tentative winner set is $W$ and bidder $i$ is active. Since $i>\max W$, her drop-out action is $\{\hat{\theta}_i\in\Theta:\hat{\theta}_i\leq v_1\}$, which contains both $v_0$ and $v_1$. Thus, $\boldsymbol{\theta}$ and $\boldsymbol{\theta}'$ continue along the same branch.
        
        Bidder $h$ subsequently stays in at price level $v_1$. If $k\geq2$, at least one bidder in $W\setminus\{k+1\}$ remains a marginal tentative winner, so the price level remains $v_1$. After the remaining challengers drop out, Case~1 of Stage~2 applies, and bidder $i$ is not queried again. If $k=1$, bidder $h$'s stay-in action raises the price level to $v_2$. After the remaining challengers drop out, Case~2 or Case~3 of Stage~2 applies. Since bidder $i$ has dropped out at the lower price level $v_1$, she does not belong to the set $D$ in Stage~2 and is again not queried. Therefore, $P^{EC}$ does not distinguish $\boldsymbol{\theta}$ and $\boldsymbol{\theta}'$.
        
        It remains to verify that $(\boldsymbol{\theta},i) \notin \Gamma(P^{EC})$. Fix $\boldsymbol{\theta}_{-i}$. Since $v_0$ and $v_1$ are the two lowest elements of $\Theta$, every alternative type $\hat{\theta}_i\notin\{v_0,v_1\}$ satisfies $\hat{\theta}_i\geq v_2$. Such a type makes bidder $i$ a winner and therefore changes the outcome. If $k=1$, bidder $i$ defeats bidder $h$: she has priority under the tie-breaking rule when $\hat{\theta}_i=v_2$ and has a higher value when $\hat{\theta}_i>v_2$. If $k\geq2$, both bidders $i$ and $h$ are winners. Thus, $v_1$ is the only type other than $v_0$ that yields the same outcome as $\boldsymbol{\theta}$, and $P^{EC}$ does not distinguish these two types. Hence, $(\boldsymbol{\theta},i)\notin\Gamma(P^{EC})$.
        
        Consequently, $(\boldsymbol{\theta},i)\in\Gamma(P^{AJ})\setminus\Gamma(P^{EC})$, which proves the lemma.
        \end{proof}

    Lemmas \ref{lemmapartition}, \ref{lemmaecaj} and \ref{lemmastrict} complete the proof of the second statement.

\subsection{Proof of the Third Statement}

Write $\Gamma^{EC}=\Gamma(P^{EC})$ and $\Pi^{EC}=\Pi(P^{EC})$. For any partitional protocol $P$ that computes $\phi$ and satisfies $\Gamma(P)\subseteq\Gamma^{EC}$, we will show that $\Pi(P)$ is finer than $\Pi^{EC}$, which implies $\Gamma^{EC}\subseteq\Gamma(P)$ by Lemma~\ref{lemmapartition}. Combining the two inclusions gives $\Gamma(P)=\Gamma^{EC}$, which rules out any protocol whose set of contextual privacy violations is a proper subset of $\Gamma^{EC}$.

The proof proceeds in two steps. First, we identify what questions $P$ can ask without creating a contextual privacy violation absent from $\Gamma^{EC}$. Second, we use these restrictions to match each path of $P$ with a path of $P^{EC}$ and thereby establish the desired refinement.

\begin{definition}
\label{defiprotect}
Let $\tilde{\boldsymbol{\Theta}} \subseteq\boldsymbol{\Theta}$ be a non-empty product set, let $j \in N$, and let $a_j\subseteq\tilde{\Theta}_j$ contain at least two types. We say that \textbf{splitting $a_j$ is prevented by $P^{EC}$ at $\tilde{\boldsymbol{\Theta}}$} if there exist a terminal node $\boldsymbol{R}\in\Pi^{EC}$ and a sub-profile $\boldsymbol{\theta}_{-j}\in\boldsymbol{R}_{-j}\cap\tilde{\boldsymbol{\Theta}}_{-j}$ such that $R_j=a_j$ and, for every $\theta_j\in R_j$ and every $\theta_j'\in\Theta \setminus R_j$,
$$
\phi(\theta_j',\boldsymbol{\theta}_{-j})
\neq
\phi(\theta_j,\boldsymbol{\theta}_{-j}).
$$
\end{definition}

Note that if splitting $a_j$ is prevented at $\tilde{\boldsymbol{\Theta}}$, then it is also prevented at $\hat{\Theta}_j\times\tilde{\boldsymbol{\Theta}}_{-j}$ for any $\hat{\Theta}_j$ satisfying $a_j\subseteq\hat{\Theta}_j\subseteq\Theta_j$.

\begin{lemma}
\label{lemmaprotectedsplit}
Let $P$ be a partitional protocol computing $\phi$ such that $\Gamma(P)\subseteq\Gamma^{EC}$. Suppose $\tilde{\boldsymbol{\Theta}}$ is a node of $P$ and splitting $a_j$ is prevented by $P^{EC}$ at $\tilde{\boldsymbol{\Theta}}$. If bidder $j$ is active at $\tilde{\boldsymbol{\Theta}}$, then $a_j$ is contained in some available action $a^*_j$ of bidder $j$, i.e., $a_j \subseteq a^*_j$.
\end{lemma}

\begin{proof}
Suppose instead that bidder $j$ is active at $\tilde{\boldsymbol{\Theta}}$ and that no available action contains $a_j$. Because the available actions partition $\tilde{\Theta}_j$, there exist $\theta_j,\theta_j'\in a_j$ that belong to distinct actions. Take a terminal node $\boldsymbol{R}$ of $P^{EC}$ and a sub-profile $\boldsymbol{\theta}_{-j} \in \boldsymbol{R}_{-j}\cap \tilde{\boldsymbol{\Theta}}_{-j}$ from Definition \ref{defiprotect}. The profiles $(\theta_j,\boldsymbol{\theta}_{-j})$ and $(\theta_j',\boldsymbol{\theta}_{-j})$ belong to distinct immediate successors of $\tilde{\boldsymbol{\Theta}}$, so $P$ distinguishes them. Both profiles belong to $\boldsymbol{R}$ and therefore have the same outcome. Hence $((\theta_j,\boldsymbol{\theta}_{-j}),j)\in\Gamma(P)$.

We next show that $((\theta_j,\boldsymbol{\theta}_{-j}),j)\notin\Gamma^{EC}$. Take any $\hat{\theta}_j\in\Theta_j$ with $\hat{\theta}_j \neq \theta_j$ and $\phi(\hat{\theta}_j,\boldsymbol{\theta}_{-j})=\phi(\theta_j,\boldsymbol{\theta}_{-j})$. Definition~\ref{defiprotect} implies $\hat{\theta}_j\in R_j$. Since $\boldsymbol{\theta}_{-j}\in\boldsymbol{R}_{-j}$ and $\boldsymbol{R}$ is a product set, both $(\hat{\theta}_j,\boldsymbol{\theta}_{-j})$ and $(\theta_j,\boldsymbol{\theta}_{-j})$ belong to the terminal node $\boldsymbol{R}$. Therefore, $P^{EC}$ does not distinguish $(\theta_j,\boldsymbol{\theta}_{-j})$ from any other type profile $(\hat{\theta}_j,\boldsymbol{\theta}_{-j})$ with the same outcome. This implies $((\theta_j,\boldsymbol{\theta}_{-j}),j)\notin\Gamma^{EC}$, contradicting $\Gamma(P)\subseteq\Gamma^{EC}$.
\end{proof}

For any node $\tilde{\boldsymbol{\Theta}}$ of $P^{EC}$ at price level $t$, define a subset of dropped-out bidders $L(\tilde{\boldsymbol{\Theta}})=\{j\in N:u_j(\tilde{\boldsymbol{\Theta}}) < t\}$. Every bidder $j\in L(\tilde{\boldsymbol{\Theta}})$ is \textit{outcome-irrelevant}: for every $\boldsymbol{\theta}_{-j}\in\tilde{\boldsymbol{\Theta}}_{-j}$ and every $\theta_j,\theta_j'\in\tilde{\Theta}_j$, we have $\phi(\theta_j,\boldsymbol{\theta}_{-j})=\phi(\theta_j',\boldsymbol{\theta}_{-j})$.

To verify this claim, first note that $L(\tilde{\boldsymbol{\Theta}})=\varnothing$ when $t=\min\Theta$. Suppose $t>\min\Theta$ and fix $j\in L(\tilde{\boldsymbol{\Theta}})$. Then, any possible value of bidder $j$ is at most $t^-$. By Observation~\ref{obs:proof}, there are $k$ tentative winners at $\tilde{\boldsymbol{\Theta}}$ whose values are at least $t$ and an additional bidder $j^*$ whose value is at least $t^-$. Therefore, bidder $j$ cannot become a winner. If $j\neq j^*$, the other $k+1$ bidders include a non-winner whose value is at least $t^-$, so changing bidder $j$'s value cannot change the highest losing value. If $j=j^*$, then $\tilde{\Theta}_j=\{t^-\}$. Thus, bidder $j$ is outcome-irrelevant.

\begin{definition}
Let $\tilde{\boldsymbol{\Theta}}^{EC}$ be a node of $P^{EC}$ and let $\tilde{\boldsymbol{\Theta}}\subseteq\tilde{\boldsymbol{\Theta}}^{EC}$ be a product set. We say that $\tilde{\boldsymbol{\Theta}}$ is \textbf{matched with} $\tilde{\boldsymbol{\Theta}}^{EC}$ if $\tilde{\Theta}_j=\tilde{\Theta}^{EC}_j$ for every $j\in N\setminus L(\tilde{\boldsymbol{\Theta}}^{EC})$.
\end{definition}

If $\tilde{\boldsymbol{\Theta}}$ is matched with $\tilde{\boldsymbol{\Theta}}^{EC}$, then $\phi$ is constant on $\tilde{\boldsymbol{\Theta}}$ if and only if it is constant on $\tilde{\boldsymbol{\Theta}}^{EC}$. The if direction follows from $\tilde{\boldsymbol{\Theta}}\subseteq\tilde{\boldsymbol{\Theta}}^{EC}$. The only-if direction follows because every bidder $j\in L(\tilde{\boldsymbol{\Theta}}^{EC})$ is outcome-irrelevant.

\begin{definition}
Let $\tilde{\boldsymbol{\Theta}}$ be an initial node of $P^{EC}$ at a price level $\min\Theta<t<\max\Theta$. Suppose that $C(\tilde{\boldsymbol{\Theta}})=\{i,n\}$, where $i<n$ is active at $\tilde{\boldsymbol{\Theta}}$. The immediate successor reached after bidder $i$ drops out is called an \textbf{irregular node}. A node of $P^{EC}$ is regular if it is not irregular.
\end{definition}

At an irregular node $\tilde{\boldsymbol{\Theta}}$ with price level $t$, bidder $n$ is active. Write
$$
a_n^1=\{t\},
\qquad
a_n^2=\{\theta_n\in\Theta:\theta_n\leq t^-\},
\qquad
a_n^3=\{\theta_n\in\Theta:\theta_n\geq t^+\}.
$$
Bidder $n$ first chooses between $a_n^1\cup a_n^2$ and $a_n^3$. If she chooses $a_n^1\cup a_n^2$, a non-trivial Stage~2 begins and she is immediately asked to choose between $a_n^1$ and $a_n^2$. The product sets $a_n^1\times\tilde{\boldsymbol{\Theta}}_{-n}$ and $a_n^2\times\tilde{\boldsymbol{\Theta}}_{-n}$ are terminal nodes with the same winner set and respective prices $t$ and $t^-$.

\begin{lemma}
\label{lemmaprotectedblocks}
Let $\tilde{\boldsymbol{\Theta}}$ be a product set matched with a non-terminal node $\tilde{\boldsymbol{\Theta}}^{EC}$ of $P^{EC}$ at price level $t$, and let $i$ be the active bidder at $\tilde{\boldsymbol{\Theta}}^{EC}$. For any bidder $j\neq i$ such that $j\notin L(\tilde{\boldsymbol{\Theta}}^{EC})$ and $|\tilde{\Theta}_j|\geq2$, splitting $\tilde{\Theta}_j$ is prevented by $P^{EC}$ at $\tilde{\boldsymbol{\Theta}}$. Furthermore:
\begin{enumerate}
\item if $\tilde{\boldsymbol{\Theta}}^{EC}$ is regular, splitting every non-singleton available action of bidder $i$ is prevented by $P^{EC}$ at $\tilde{\boldsymbol{\Theta}}$;
\item if $\tilde{\boldsymbol{\Theta}}^{EC}$ is irregular, splitting every non-singleton set among $a_n^1$, $a_n^2$, and $a_n^3$ is prevented by $P^{EC}$ at $\tilde{\boldsymbol{\Theta}}$.
\end{enumerate}
\end{lemma}

\begin{proof}
Fix one of the non-singleton sets whose split is claimed to be prevented by $P^{EC}$ at $\tilde{\boldsymbol{\Theta}}$, and denote the corresponding bidder and set by $j$ and $a_j$. There are four cases. In each case, we construct a continuation of $\tilde{\boldsymbol{\Theta}}^{EC}$ to a terminal node $\boldsymbol{R}\in\Pi^{EC}$ such that $R_j=a_j$. The continuation never queries a bidder in $L(\tilde{\boldsymbol{\Theta}}^{EC})$. Hence $R_l=\tilde{\Theta}^{EC}_l\supseteq\tilde{\Theta}_l$ for every $l\in L(\tilde{\boldsymbol{\Theta}}^{EC})$. For every bidder $l\notin L(\tilde{\boldsymbol{\Theta}}^{EC})$, matching gives $\tilde{\Theta}_l=\tilde{\Theta}^{EC}_l$, while $R_l\subseteq\tilde{\Theta}^{EC}_l$. It follows that $\boldsymbol{R}_{-j}\cap\tilde{\boldsymbol{\Theta}}_{-j}\neq\varnothing$. We aim to show that, whenever $R_j \subsetneq \Theta$, for any $\boldsymbol{\theta}_{-j} \in \boldsymbol{R}_{-j} \cap \tilde{\boldsymbol{\Theta}}_{-j}$, any $\theta_j \in R_j$, and any $\theta'_j \in \Theta \setminus R_j$, $\phi(\theta_j,\boldsymbol{\theta}_{-j}) \neq \phi(\theta_j',\boldsymbol{\theta}_{-j})$; thus splitting $a_j$ is prevented by $P^{EC}$ at $\tilde{\boldsymbol{\Theta}}$ by Definition \ref{defiprotect}. Since the outcome at $\boldsymbol{R}$ equals $\phi(\theta_j,\boldsymbol{\theta}_{-j})$, we equivalently show that $\phi(\theta_j',\boldsymbol{\theta}_{-j})$ differs from the outcome at $\boldsymbol{R}$.

\medskip

\noindent \textit{Case 1: bidder $j\neq i$ has not dropped out before $\tilde{\boldsymbol{\Theta}}^{EC}$ and $j \in W(\tilde{\boldsymbol{\Theta}}^{EC})$}. Consider splitting $\tilde{\Theta}_j$. If $\tilde{\boldsymbol{\Theta}}^{EC}$ is in Stage~2, let the active bidder $i$ choose the action that sets the price to $t$. If $\tilde{\boldsymbol{\Theta}}^{EC}$ is in Stage~1, from $\tilde{\boldsymbol{\Theta}}^{EC}$ onward, let every active bidder drop out at each subsequent Stage~1 node; if a non-trivial Stage~2 is reached, arbitrarily choose a continuation to a terminal node. In either case, the continuation reaches a terminal node $\boldsymbol{R}$ at which bidder $j$ is a winner. Bidder $j$ is never queried, so $R_j=\tilde{\Theta}^{EC}_j=\tilde{\Theta}_j$.

If $R_j=\Theta$, the condition in Definition~\ref{defiprotect} is vacuous. Otherwise, take any $\theta_j'\in\Theta \setminus R_j$ and any $\boldsymbol{\theta}_{-j} \in \boldsymbol{R}_{-j}$. Since $\theta_j' < \ell_j(\tilde{\boldsymbol{\Theta}}^{EC})$, $(\theta'_j,\boldsymbol{\theta}_{-j})$ falls in a terminal node $\boldsymbol{R}'$ of $P^{EC}$ before which bidder $j$ dropped out at some predecessor of $\tilde{\boldsymbol{\Theta}}^{EC}$. Since a bidder can never be a winner if she drops out in $P^{EC}$, bidder $j$ is not a winner at $\boldsymbol{R}'$ and thus not a winner in $\phi(\theta'_j,\boldsymbol{\theta}_{-j})$. Hence, $\phi(\theta'_j,\boldsymbol{\theta}_{-j})$ differs from the outcome at $\boldsymbol{R}$.

\medskip

\noindent \textit{Case 2: Bidder $j \neq i$ has not dropped out before $\tilde{\boldsymbol{\Theta}}^{EC}$ and $j \notin W(\tilde{\boldsymbol{\Theta}}^{EC})$}. Consider splitting $\tilde{\Theta}_j$. By Observation~\ref{obs:proof}, $\tilde{\boldsymbol{\Theta}}^{EC}$ is in Stage~1, $\tilde{\Theta}^{EC}_j=\tilde{\Theta}_j=\Theta$, and $j>\max (W(\tilde{\boldsymbol{\Theta}}^{EC}) \cup \{i\})$. From $\tilde{\boldsymbol{\Theta}}^{EC}$ onward, let every active bidder stay in at each subsequent Stage~1 node. In this continuation, only bidders in $W(\tilde{\boldsymbol{\Theta}}^{EC})$ or bidder $i$ can be active, thus bidder $j$ is never queried. The continuation eventually raises the price level to $\max \Theta$ and terminates at a node $\boldsymbol{R}$ with $R_j=\Theta$. The condition in Definition~\ref{defiprotect} is vacuous.

\medskip

\noindent \textit{Case 3: bidder $j\neq i$ has dropped out before $\tilde{\boldsymbol{\Theta}}^{EC}$ and $j\notin L(\tilde{\boldsymbol{\Theta}}^{EC})$}. Consider splitting $\tilde{\Theta}_j$. By Observation~\ref{obs:proof}, $\tilde{\Theta}^{EC}_j=\{t'\}$ or $\tilde{\Theta}^{EC}_j=\{\theta_j\in\Theta_j:\theta_j\leq t'\}$ for some $t'\leq t$. Since $j\notin L(\tilde{\boldsymbol{\Theta}}^{EC})$, we have $u_j(\tilde{\boldsymbol{\Theta}}^{EC})\geq t$, and hence $t'=t$. The singleton case requires no argument, so consider $\tilde{\Theta}_j=\tilde{\Theta}^{EC}_j=\{\theta_j\in\Theta_j:\theta_j\leq t\}$.

If $\tilde{\boldsymbol{\Theta}}^{EC}$ is in Stage~2, let the active bidder $i$ choose the action that sets the price to $t$. If $\tilde{\boldsymbol{\Theta}}^{EC}$ is in Stage~1, let bidder $i$ stay in and let every active bidder drop out at each subsequent Stage~1 node; and if a non-trivial Stage~2 is reached which only happens when bidder $i$'s stay-in action raises the price level to $t^+$, choose the continuation on which the final price is $t$. In either case, bidder $j$ is not queried, and the continuation reaches a terminal node $\boldsymbol{R}$ such that the price is $t$, bidder $j$ is not a winner, and $R_j=\tilde{\Theta}^{EC}_j=\tilde{\Theta}_j$. If $R_j=\Theta$, the condition in Definition~\ref{defiprotect} is vacuous. Otherwise, take any $\theta_j'\in\Theta \setminus R_j$. For any $\boldsymbol{\theta}_{-j}\in\boldsymbol{R}_{-j}$, $\phi(\theta_j',\boldsymbol{\theta}_{-j})$ either makes bidder $j$ a winner or makes $\theta_j'>t$ the price. Hence, $\phi(\theta'_j,\boldsymbol{\theta}_{-j})$ differs from the outcome at $\boldsymbol{R}$.

\medskip

\noindent \textit{Case 4: bidder $j=i$}.

First, suppose $\tilde{\boldsymbol{\Theta}}^{EC}$ is in Stage~2. The action $\{t\}$ is a singleton, so only the possibly non-singleton action $a_i=\{\theta_i\in\Theta_i:\theta_i\leq t^-\}$ requires consideration. Let bidder $i$ choose this action, and let every subsequently queried bidder reject price $t$. The resulting terminal node $\boldsymbol{R}$ has price $t^-$, satisfies $R_i=a_i$, and does not include bidder $i$ as a winner. For any $\theta_i'\in\Theta \setminus R_i$ and any $\boldsymbol{\theta}_{-i} \in \boldsymbol{R}_{-i}$, $\phi(\theta_i',\boldsymbol{\theta}_{-i})$ either makes bidder $i$ a winner or has price $\theta_i'>t^-$. Thus $\phi(\theta_i',\boldsymbol{\theta}_{-i})$ differs from the outcome at $\boldsymbol{R}$. 

Second, consider a stay-in action $a_i$ when $\tilde{\boldsymbol{\Theta}}^{EC}$ is in Stage~1. From $\tilde{\boldsymbol{\Theta}}^{EC}$ onward, let bidder $i$ stay in and let every active bidder drop out at each subsequent Stage~1 node; if a non-trivial Stage~2 is reached because bidder $i$'s action raises the price level to $t^+$, choose a branch on which the final price is $t^+$. This continuation reaches a terminal node $\boldsymbol{R}$ such that bidder $i$ is a winner and $R_i=a_i$. Take any $\theta_i'\in\Theta \setminus R_i$ and any $\boldsymbol{\theta}_{-i} \in \boldsymbol{R}_{-i}$. Since $\theta_i' < \min a_i$, $(\theta'_i,\boldsymbol{\theta}_{-i})$ falls in a terminal node $\boldsymbol{R}'$ of $P^{EC}$ before which bidder $i$ dropped out at $\tilde{\boldsymbol{\Theta}}^{EC}$ or at some predecessor of $\tilde{\boldsymbol{\Theta}}^{EC}$. Since a bidder can never be a winner if she drops out in $P^{EC}$, bidder $i$ is not a winner at $\boldsymbol{R}'$ and thus not a winner in $\phi(\theta'_i,\boldsymbol{\theta}_{-i})$. Hence, $\phi(\theta'_i,\boldsymbol{\theta}_{-i})$ differs from the outcome at $\boldsymbol{R}$.

Third, consider a drop-out action $a_i$ when $\tilde{\boldsymbol{\Theta}}^{EC}$ is a regular Stage~1 node. If $a_i$ is non-singleton, Observation~\ref{obs:proof} implies that $a_i=\{\theta_i\in\Theta_i:\theta_i\leq t\}$ with $t>\min\Theta$. We construct, in two subcases, a continuation of $\tilde{\boldsymbol{\Theta}}^{EC}$ leading to a terminal node $\boldsymbol{R}$ such that $R_i=a_i$, $i$ is not a winner, and the price is $t$. (i) If $i=n$, let bidder $i$ drop out; and if a non-trivial Stage~2 is reached, let the first queried bidder, who is different from $i$ since $\tilde{\boldsymbol{\Theta}}^{EC}$ is regular, choose price $t$. (ii) If $i<n$, let bidder $i$ drop out, let the next active challenger stay in, and let every later active challenger in Stage~1 drop out; and if a non-trivial Stage~2 is reached because this stay-in action raises the price level to $t^+$, choose the branch on which the final price is $t$. In each subcase, for any $\theta_i'\in\Theta \setminus R_i$ and any $\boldsymbol{\theta}_{-i} \in \boldsymbol{R}_{-i}$, $\phi(\theta_i',\boldsymbol{\theta}_{-i})$ either makes bidder $i$ a winner or has price $\theta_i'>t$. Thus $\phi(\theta_i',\boldsymbol{\theta}_{-i})$ differs from the outcome at $\boldsymbol{R}$.

Finally, suppose $\tilde{\boldsymbol{\Theta}}^{EC}$ is irregular, so $i=n$. The set $a_n^1=\{t\}$ is a singleton, and $a_n^3$ is a stay-in action discussed above. It remains to consider a non-singleton set $a_n^2=\{\theta_n\in\Theta_n:\theta_n\leq t^-\}$. By the property of an irregular node, $\boldsymbol{R}=a_n^2\times\tilde{\boldsymbol{\Theta}}^{EC}_{-n}$ is a terminal node at which the price is $t^-$, bidder $n$ is not a winner, and $R_n=a_n^2$. For any $\theta_n'\in\Theta \setminus R_n$ and any $\boldsymbol{\theta}_{-n} \in \boldsymbol{R}_{-n}$, $\phi(\theta_n',\boldsymbol{\theta}_{-n})$ either makes bidder $n$ a winner or has price $\theta_n'>t^-$. Thus $\phi(\theta_n',\boldsymbol{\theta}_{-n})$ differs from the outcome at $\boldsymbol{R}$.

\medskip

Cases~1--3 exhaust all bidders $j\neq i$ with $j\notin L(\tilde{\boldsymbol{\Theta}}^{EC})$. For bidder $i$, Case~4 covers Stage~2 actions, both Stage~1 actions at every regular node, and all three sets at every irregular node. This proves the lemma.
\end{proof}

\begin{lemma}
\label{lemmairregularbridge}
Let $\tilde{\boldsymbol{\Theta}}$ be a product set matched with an irregular node $\tilde{\boldsymbol{\Theta}}^{EC}$, fix $q\in\{1,2\}$, and set $a_n=a_n^q\cup a_n^3$. Let $\tilde{\boldsymbol{\Theta}}' \subseteq a_n\times\tilde{\boldsymbol{\Theta}}_{-n}$ be a non-empty product set that differs from $a_n\times\tilde{\boldsymbol{\Theta}}_{-n}$ only in the coordinates of bidders in $L(\tilde{\boldsymbol{\Theta}}^{EC})$. Then, splitting every non-singleton set among $a_n^q$ and $a_n^3$ is prevented by $P^{EC}$ at $\tilde{\boldsymbol{\Theta}}'$. Moreover, for any bidder $j\notin L(\tilde{\boldsymbol{\Theta}}^{EC})\cup\{n\}$ with $|\tilde{\Theta}'_j|\geq2$, splitting $\tilde{\Theta}'_j$ is prevented by $P^{EC}$ at $\tilde{\boldsymbol{\Theta}}'$.
\end{lemma}

\begin{proof}
    This lemma follows from the same constructions as Lemma~\ref{lemmaprotectedblocks}. For each non-singleton set in $\{a_n^q,a_n^3\}$, use the corresponding construction from Case~4 of Lemma~\ref{lemmaprotectedblocks}. For any bidder $j\notin L(\tilde{\boldsymbol{\Theta}}^{EC})\cup\{n\}$ with $|\tilde{\Theta}'_j|\geq2$, since $\tilde{\boldsymbol{\Theta}}^{EC}$ is an irregular node and $\tilde{\Theta}'_j=\tilde{\Theta}^{EC}_j$, $j$ can only be a tentative winner at $\tilde{\boldsymbol{\Theta}}^{EC}$. Apply the construction from Case~1 of Lemma~\ref{lemmaprotectedblocks}: from $\tilde{\boldsymbol{\Theta}}^{EC}$ onward, bidder $n$ first chooses the drop-out action $a_n^1\cup a_n^2$, and then chooses $a_n^q$.
    \end{proof}

\begin{lemma}
\label{lemmacp}
If a partitional protocol $P$ is more contextually private than $P^{EC}$, it must induce a final partition $\Pi(P)$ that is finer than $\Pi^{EC}$.
\end{lemma}

\begin{proof}
Let $P$ be an arbitrary partitional protocol computing $\phi$ such that $\Gamma(P)\subseteq\Gamma^{EC}$. Fix an arbitrary terminal node $\boldsymbol{R}$ of $P$ and a path from the initial node to $\boldsymbol{R}$. We show, by induction, that $\boldsymbol{R}$ is contained in a terminal node $\boldsymbol{R}^{EC}$ of $P^{EC}$. The initial nodes in $P$ and $P^{EC}$ are matched since they are equal. Take any node $\tilde{\boldsymbol{\Theta}}$ on the chosen path that is matched with some node $\tilde{\boldsymbol{\Theta}}^{EC}$ of $P^{EC}$.

\medskip

\textbf{Suppose $\phi$ is not constant on $\tilde{\boldsymbol{\Theta}}$.} Then $\phi$ is not constant on $\tilde{\boldsymbol{\Theta}}^{EC}$, so both nodes are non-terminal. Let bidder $i$ be active at $\tilde{\boldsymbol{\Theta}}^{EC}$. Lemmas~\ref{lemmaprotectedsplit} and~\ref{lemmaprotectedblocks} imply that the active bidder at $\tilde{\boldsymbol{\Theta}}$ is either bidder $i$ or a bidder in $L(\tilde{\boldsymbol{\Theta}}^{EC})$. There are three cases.

\medskip

\noindent \textit{Case 1: a bidder $j\in L(\tilde{\boldsymbol{\Theta}}^{EC})$ is active at $\tilde{\boldsymbol{\Theta}}$}. Let $\tilde{\boldsymbol{\Theta}}'$ be the immediate successor on the chosen path. Since $\tilde{\boldsymbol{\Theta}}'$ differs from $\tilde{\boldsymbol{\Theta}}$ only in bidder $j$'s coordinate, it remains matched with $\tilde{\boldsymbol{\Theta}}^{EC}$. The induction continues with $\tilde{\boldsymbol{\Theta}}$ being replaced by $\tilde{\boldsymbol{\Theta}}'$.

\medskip

\noindent \textit{Case 2: bidder $i$ is active at $\tilde{\boldsymbol{\Theta}}$, and $\tilde{\boldsymbol{\Theta}}^{EC}$ is regular}. Notice that bidder $i$ has exactly two available actions at $\tilde{\boldsymbol{\Theta}}^{EC}$, and Lemma~\ref{lemmaprotectedblocks} implies that each of them must be contained in some action available at $\tilde{\boldsymbol{\Theta}}$. Therefore, bidder $i$'s available actions at $\tilde{\boldsymbol{\Theta}}$ coincide with those at $\tilde{\boldsymbol{\Theta}}^{EC}$.

Let $a_i$ be the action taken on the chosen path. The immediate successors of $\tilde{\boldsymbol{\Theta}}$ and $\tilde{\boldsymbol{\Theta}}^{EC}$ after $a_i$ remain matched. The induction continues with $\tilde{\boldsymbol{\Theta}}$ being replaced by its immediate successor.

\medskip

\noindent \textit{Case 3: bidder $i=n$ is active at $\tilde{\boldsymbol{\Theta}}$, and $\tilde{\boldsymbol{\Theta}}^{EC}$ is irregular}. Lemmas~\ref{lemmaprotectedsplit} and~\ref{lemmaprotectedblocks} imply that the action $a_n$ taken on the chosen path is one of $a_n^1$, $a_n^2$, $a_n^3$, $a_n^1\cup a_n^2$, $a_n^1\cup a_n^3$, and $a_n^2\cup a_n^3$.

If $a_n$ is one of $a_n^1$, $a_n^2$, $a_n^3$, or $a_n^1\cup a_n^2$, then $a_n\times\tilde{\boldsymbol{\Theta}}^{EC}_{-n}$ is a node of $P^{EC}$. The immediate successor $a_n\times\tilde{\boldsymbol{\Theta}}_{-n}$ of $\tilde{\boldsymbol{\Theta}}$ is matched with $a_n\times\tilde{\boldsymbol{\Theta}}^{EC}_{-n}$. The induction continues with $\tilde{\boldsymbol{\Theta}}$ being replaced by $a_n\times\tilde{\boldsymbol{\Theta}}_{-n}$.

It remains to consider $a_n=a_n^q\cup a_n^3$ for some $q\in\{1,2\}$. By Lemma~\ref{lemmairregularbridge}, along the chosen path, only outcome-irrelevant bidders in $L(\tilde{\boldsymbol{\Theta}}^{EC})$ can be active before bidder $n$ acts again. Furthermore, since $P$ computes $\phi$ and bidder $n$'s different possible types can lead to different sets of winners, $P$ cannot terminate before bidder $n$ acts again. As the type space is finite, bidder $n$ must become active after finitely many actions by bidders in $L(\tilde{\boldsymbol{\Theta}}^{EC})$. At that point, bidder $n$ must choose between $a_n^q$ and $a_n^3$ by Lemma~\ref{lemmairregularbridge}. Let $b_n\in\{a_n^q,a_n^3\}$ be the action taken on the chosen path and let $\tilde{\boldsymbol{\Theta}}'$ be the corresponding immediate successor. Note that $\tilde{\boldsymbol{\Theta}}^{EC'}=b_n\times\tilde{\boldsymbol{\Theta}}^{EC}_{-n}$ is a successor of $\tilde{\boldsymbol{\Theta}}^{EC}$. Since $L(\tilde{\boldsymbol{\Theta}}^{EC})\subseteq L(\tilde{\boldsymbol{\Theta}}^{EC'})$ and $\tilde{\Theta}'_j=\tilde{\Theta}^{EC'}_j$ for any bidder $j \notin L(\tilde{\boldsymbol{\Theta}}^{EC})$, $\tilde{\boldsymbol{\Theta}}'$ and $\tilde{\boldsymbol{\Theta}}^{EC'}$ are matched. The induction continues with $\tilde{\boldsymbol{\Theta}}$ being replaced by $\tilde{\boldsymbol{\Theta}}'$.

\medskip

\textbf{Suppose $\phi$ is constant on $\tilde{\boldsymbol{\Theta}}$.} Then $\phi$ is constant on $\tilde{\boldsymbol{\Theta}}^{EC}$. At every non-terminal node of $P^{EC}$, $\phi$ is non-constant: at a Stage~1 node, a potential challenger can affect the winner set, while at a non-terminal Stage~2 node, the remaining branches can lead to different prices. Hence, $\tilde{\boldsymbol{\Theta}}^{EC}$ is terminal. As $\boldsymbol{R}$ is a successor of $\tilde{\boldsymbol{\Theta}}$, we have $\boldsymbol{R}\subseteq\tilde{\boldsymbol{\Theta}}\subseteq\tilde{\boldsymbol{\Theta}}^{EC}$. The induction terminates.

\medskip

Since the protocol $P$ computes $\phi$, $\phi$ is constant on $\boldsymbol{R}$. Therefore, the induction above must terminate at some node $\tilde{\boldsymbol{\Theta}}$ at which $\phi$ is constant. We have shown that the arbitrary terminal node $\boldsymbol{R}$ of $P$ is contained in some terminal node $\boldsymbol{R}^{EC}$ of $P^{EC}$. Hence $\Pi(P)$ is finer than $\Pi^{EC}$.
\end{proof}

By Lemma~\ref{lemmapartition} and Lemma~\ref{lemmacp}, if the set of contextual privacy violations produced by a partitional protocol $P$ computing $\phi$ satisfies $\Gamma(P)\subseteq \Gamma^{EC}$, then $\Gamma(P)= \Gamma^{EC}$. This establishes that $P^{EC}$ is maximally contextually private.

\newpage
\singlespacing
\bibliographystyle{apalike}
\bibliography{CC}
\end{document}